\documentclass[twocolumn]{aastex7}

\usepackage{color}
\usepackage{booktabs}
\usepackage{longtable}
\usepackage{soul}
\usepackage{bigstrut}
\usepackage{graphicx}
\usepackage{amsmath}

\usepackage{mathrsfs}
\usepackage{appendix}
\usepackage{tablefootnote}
\usepackage{tikz}
\usepackage{subcaption}

\usepackage{hyperref}
\usepackage{nameref}

\definecolor{DarkGreen}{RGB}{32,140,34}

\let\listofchanges\undefined
\usepackage[deletedmarkup=xout,commentmarkup=uwave,commandnameprefix=ifneeded]{changes}

\newcommand{\Msun}{M_\odot}
\newcommand{\Mc}{\mathcal{M}}

\newcommand{\drw}{\mathrm{DRW}}

\graphicspath{{./}{figures/}}

\revised{\today}

\shorttitle{SMBH Binaries in PTF}
\shortauthors{Xin et al.}

\begin{document}

\title{Testing gravitational-wave-driven chirp from SMBH binaries using PTF observations}

\correspondingauthor{Chengcheng Xin}

\author[0000-0003-3106-8182]{Chengcheng Xin}
\affil{Harvard University, Black Hole Initiative, 20 Garden Street, Cambridge, MA, 02138, USA}
\affil{Center for Astrophysics, Harvard \& Smithsonian, 60 Garden Street, Cambridge, MA 02138, USA}
\email[show]{chengcheng.xin@cfa.harvard.edu}

\author[0000-0002-5814-4061]{Ashley Villar}
\affil{Center for Astrophysics, Harvard \& Smithsonian, 60 Garden Street, Cambridge, MA 02138, USA}
\email{ashleyvillar@cfa.harvard.edu}

\author[0000-0000-0000-0000]{Maria Charisi}
\affil{Department of Physics and Astronomy, Washington State University, Pullman, WA 99163, USA}
\affil{Institute of Astrophysics, FORTH, GR-71110, Heraklion, Greece}
\email{}

\begin{abstract}
We test whether the Palomar Transient Factory (PTF) quasar lightcurves contain evidence for gravitational wave (GW)-driven chirps from inspiraling supermassive black hole binaries.  We apply a Bayesian chirp-plus-damped-random-walk (DRW) model to PTF-matched simulations and to 35,383 observed quasars.  The injection study shows that PTF cadence and baseline can recover a periodic component most efficiently for periods of roughly three months to one year when the chirp amplitude is a few times larger than the stochastic component.  The same simulations also show that a DRW realization can mimic a few coherent periodic cycles, but it does not produce a significant frequency derivative.  Applying a $z_{\rm A,th}=5$ amplitude threshold to the real PTF sample yields 33 apparent multi-cycle chirp-model fits.  These fits are not persistent when the time baseline is extended with ASAS-SN and ZTF data, indicating that no evidence of GW-driven chirp is found in the PTF sample.
DRW-only simulations overpredict the number of simpler periodicity-like detections, so amplitude and frequency significance alone cannot separate chirps from DRW noise.


\end{abstract}

\section{Introduction}
\label{sec:intro}
Supermassive black holes (SMBHs) are ubiquitous in the nuclei of massive galaxies, and hierarchical galaxy mergers provide a natural route to forming supermassive black hole binaries (SMBHBs).  It is reasonable to assume that the most bright active galactic nuclei (AGNs) are associated with inspiraling SMBHBs \citep{Begelman+1980,KauffmannHaehnelt2000,AlexanderHickox2012,Goulding+2018}. 
This picture rests on two assumptions: (i) at least some AGNs are triggered by galaxy mergers, and (ii) accreting binaries produce quasar-like luminosities, as found in simulations \citep{Noble2012,DOrazio2013,Farris2015,ShiKrolik2015}.
Additionally, compact SMBHBs with masses $10^8-10^{10}{\rm M_{\odot}}$ and orbital periods of $\sim$ years likely produce  the gravitational-wave (GW) background observed by pulsar timing arrays \citep{Agazie2023b,Casey-Clyde2024,Kis-Toth2025}. The newly operating Legacy Survey of Space and Time (LSST) by the Vera C. Rubin Observatory is expected to observe $\sim 5-100$ million quasars during its 10-year lifespan, extending the current AGNs catalog to previously unexplored parameter space, down to masses of $10^5{\rm M_{\odot}}$ and up to $z\sim 6$ \citep{Xin2021,Viitanen2026AGILE}, although recent work has highlighted the challenge to identify such low-mass quasars \citep{Davies2026}. 

An SMBHB can reveal itself before coalescence through electromagnetic (EM) variability. A circumbinary disc can develop a central cavity, while streams crossing the cavity feed minidiscs around the individual black holes \citep[e.g.][]{Farris2015,Zrake2021,Westernacher-Schneider2022,Siwek2023,Tiede2024,Cocchiararo2024,Garg+2026,Oneill+2026}. The orbital perturbation of these streams and the associated accretion-rate modulation can imprint variability on approximately the orbital timescale \citep{Haiman2009a,DOrazio2023,LaiMunoz2023,Bogdanovic2022}.  
Relativistic Doppler boosting (DB) of emission from orbiting mini-disks provides another periodic signal (sinusoidal in the limit of circular orbits), particularly for unequal-mass binaries \citep{DOrazio2015,Xin2020}. Hydrodynamic variability, self-lensing, and eccentricity can produce nonsinusoidal (spikey or saw-toothed-shaped) and more noisy, multicomponent lightcurves \citep[e.g.][]{DOrazio2018,Hu2020,Davelaar2022a,DOrazio2024,Davis2024,Park2026,Siwek2026calypso}. 

These mechanisms motivate time-domain searches for unresolved sub-parsec binaries.  
Optical time-domain surveys have produced a growing but unsettled catalog of SMBHB candidates, through systematic searches for periodic variability in AGN lightcurves.  The Catalina Real-time Transient Survey (CRTS) search has identified 111 periodic candidates in a sample of roughly 250,000 quasars \citep{Graham2015a}, including the well-known candidate PG~1302$-$102 \citep{Graham2015b,DOrazio2015,Xin2020}.  Using a more highly sampled dataset from PTF, \citet{Charisi2016} reported 50 candidates in a sample of roughly 35,000 quasars.
Subsequent searches using Panoramic Survey Telescope and Rapid Response System (Pan-STARRS), the Dark Energy Survey (DES), the Zwicky Transient Facility (ZTF) and Gaia have extended the candidate list and the range of cadences and baselines \citep{Chen2020,Liu2019,Huijse2025,Foustoul2025,Luo2025}. These results demonstrate the power of optical monitoring due to the wide sky coverage and depth of existing optical surveys.  

However, these candidates are difficult to detect and confirm due to (i) the stochastic quasar variability, (ii) the sub-optimality of periodicity search tools (e.g., the Lomb--Scargle periodogram) in the presence of red noise \citep{Robnik2024,Lin2026}, and (iii) the lack of understanding of both binary variability and intrinsic AGN noise. 
For instance, searches that applied Bayesian model selection at some stage \citep{Chen2020,Liu2019,Foustoul2025}had to assume a specific model both for periodicity and for quasar noise.
Most candidates are identified from a modest (between 1.5 to 5) number of cycles, and their interpretation depends on how the stochastic null hypothesis is constructed and on whether the variability persists when the baseline is extended \citep{ElBadry2025}.
In particular, the combination of the stochastic quasar variability and the limited baselines can generate variability that resembles a few cycles of periodicity  \citep{Vaughan2016}. Additionally,  the permitted periods observed are affected by the seasonal gaps and cadence aliases. 

Several classes of methods are used to search for periodicity.  The generalized Lomb-Scargle periodogram \citep[LSP;][]{Lomb1976,Scargle1982} is a natural first tool for identifying sinusoidal-like binary signals from irregularly sampled data. However due to the obscuration of stochastic AGN noise and potential presence of chirp in the underlying binary variability, LSP is suboptimal in such selection \citep{Robnik2024,Lin2026,Bertassi2026}. More involved, typically Bayesian-based techniques \citep{Zhu2020,Witt2022,Davis2024} have been developed in recent years, in effort to search also for a variety of periodicity shapes \citep{Bertassi2026} and chirp \citep{Xin2026}, while other techniques use a combination of LSP + Bayesian analysis to improve the  search efficacy and efficiency \citep{Banaszak2026}.

In this work, we revisit the PTF sample, which was initially analyzed in 
\citet{Charisi2016}. They searched for periodicity using the 
LSP and quantified the significance of each peak with simulations of damped-random-walk (DRW) noise. The simulations were tailored to each quasar and accounted for trial factors from analyzing a large sample and examining multiple frequencies. They reported 50 sources with periodicity significant relative to the DRW null and 33 that remained significant after adding additional optical data. \citet{Robnik2024} also revisited this search, using a null-signal template method and did not find any significant candidates. Here we search for an alternative semi-periodic variability known as chirp, using methods described in \citet{Xin2026}.  
%
Specifically, we search for not only the orbital frequency but also a GW-driven frequency evolution imprint on the orbital frequency derivative, or an ``EM chirp", as a more robust signature than periodicity alone that quasar red noise cannot easily reproduce. For a GW-driven circular binary, the frequency derivative grows rapidly with frequency, as $\dot f_{\rm GW}\propto\Mc^{5/3}f_{\rm GW}^{11/3}$\citep{P.C.PETERS1963}, where $\Mc$ is chirp mass and $f_{\rm GW}$ is GW frequency, so a measurable phase acceleration would directly probe the late inspiral. Therefore, our analysis differs from the earlier PTF analyses in that the model includes a frequency derivative. A candidate is judged on evidence for a GW-driven frequency evolution rather than on periodicity alone.

We organize the manuscript as follows. In \S~\ref{sec:sims}, we describe the PTF-matched DRW and chirp injection simulations, and \S~\ref{sec:bayes} introduces the Bayesian chirp-plus-DRW model, its priors, and the detection statistics. In \S~\ref{sec:results_inj}, we assess the signal recovery and sensitivity to chirp injections, use them to define the detection thresholds, and examine the PTF window function and its aliases. In \S~\ref{sec:chirp_data}, we apply these thresholds to the full sample of 35,383 PTF quasars and compare the observed candidate yield with DRW-only simulations. In \S~\ref{sec:baseline}, we extend the baselines of the selected candidates with ASAS-SN and ZTF data, compare chirp-plus-conditioned-DRW and conditioned-DRW fits for the leading candidate, and explain why we conclude that all of the candidates are false positives. We then explain why false detections are not avoided even though the threshold was calibrated on PTF-matched simulations. We summarize our findings and their implications for identifying persistent, GW-driven chirps in time-domain surveys in \S~\ref{sec:summary}.


\section{PTF-matched simulations}
\label{sec:sims}

We apply the Bayesian analysis developed by \citet{Xin2026} to the PTF quasar sample from \citet{Charisi2016}.  
PTF was a wide-field survey on the 1.2-m Samuel Oschin telescope at Palomar Observatory, whose 7.26 deg$^2$ camera observed mainly in the Mould-$R$ and SDSS-$g$ bands \citep{Law2009,Rau2009}. In 60-s exposures, it reached a $5\sigma$ depth of $m_R\approx20.6$ and $m_g\approx21.3$ under median seeing of $2''$ \citep[see][for details]{Charisi2016}.

The sample analyzed in \citet{Charisi2016} contains 35,383 spectroscopically confirmed quasars. 
PTF sampling was highly heterogeneous, and the quasar lightcurves differ in baseline and number of observations. After nightly binning, a typical lightcurve in our sample has $\sim 100-2000$ data points over a baseline of $\sim1-4$ yr, with a median cadence of 3-d, observing seasons separated by gaps of 4.5-10 months, and a median photometric uncertainty of 0.06 mag.

In each lightcurve, the observations were binned by integer modified Julian date (MJD), yielding at most one measurement per night. Within each nightly bin, we calculated the magnitude and representative MJD as inverse-variance-weighted means, using \(w_i=\sigma_i^{-2}\); the uncertainty of each binned magnitude was calculated as \((\sum_i w_i)^{-1/2}\). Also see \cite{Charisi2016} for details. 

Our purpose here is to determine whether the chirp parameters can be constrained given the quality of the PTF lightcurves. We also calibrate the false-alarm rate using mock lightcurves with properties as the real AGN dataset before analyzing the lightcurves.
We broadly adopt the method for lightcurve simulations from \cite{Xin2026}. Here, we briefly summarize a few key steps and highlight the differences in the mock lightcurve and population simulations using the PTF observations. 

\begin{figure}
    \centering
    \includegraphics[width=\columnwidth]{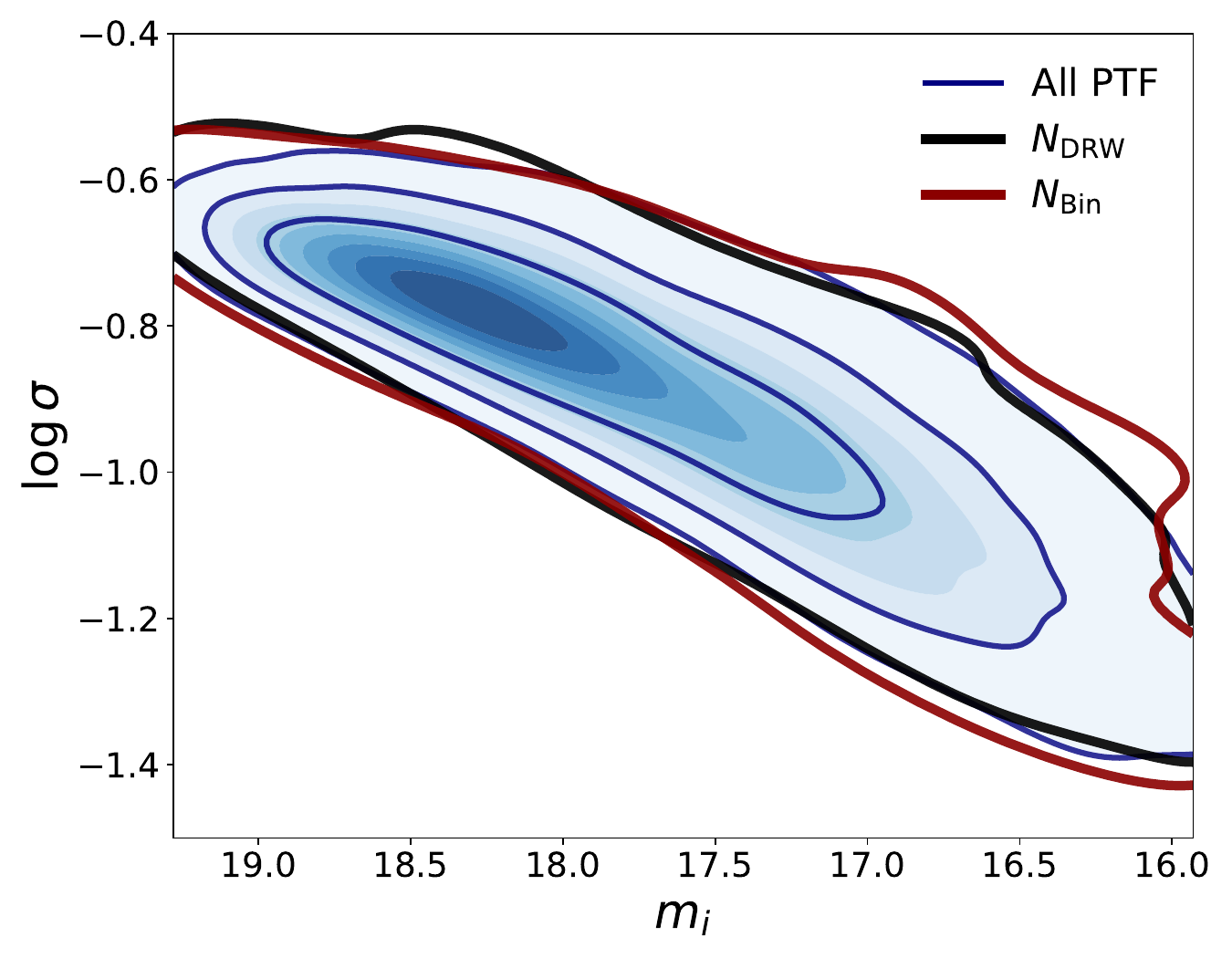}
    \caption{Mean magnitude ($m_i$) and variability amplitude (a.k.a standard deviation of the lightcurves; $\sigma$) for the full PTF sample (blue), the DRW simulations (black), and the binary simulations (red).  The simulated populations cover the observed survey locus.}
    \label{fig:mi_sigma}
\end{figure}

We first randomly select 5000 PTF lightcurves with time samplings representative of the full sample. We visually confirm that the mean magnitudes and variability amplitudes of the sub-set reflect the underlying distribution, as shown in Figure~\ref{fig:mi_sigma}. Then we generate DRW-only lightcurves with variability modeled as a Gaussian process with covariance
\begin{equation}
    K(t_1,t_2)=\sigma^2\exp\left(-\frac{|t_1-t_2|}{\tau}\right),
    \label{eq:drw}
\end{equation}
where $\sigma$ is the characteristic variability amplitude and $\tau$ is the characteristic timescale.  
For each selected time sampling, we use the observed scatter (standard deviation) for the values of $\sigma$ and assign $\tau$ using the empirical quasar relation of \citet{MacLeod2010}.  This construction deliberately considers the noise scale and survey sampling while retaining the simplicity of a stationary Gaussian DRW.

We then select 500 additional PTF lightcurves with distinct time samplings and inject into a DRW realization a deterministic ``chirping DB" model, i.e. a sinusoid with a frequency derivative.  We write the signal in terms of its instantaneous observed orbital frequency $f(t)$ as
\begin{equation}
 S_{\rm chirp}(t)=A\sin\left[\phi_0+2\pi\int_{t_0}^{t}f(t')\,dt'\right],
 \label{eq:chirp}
\end{equation}
where $A$ is the amplitude, $\phi_0$ is a phase. The frequency evolution is controlled by $\dot f$, which for a circular GW-driven inspiral scales as $\dot f_{\rm GW}\propto \Mc^{5/3}f_{\rm GW}^{11/3}$, with $\Mc$ the chirp mass, given by
\begin{equation} \label{eq:chirp_mass}
    \Mc = \bigg[ \frac{q}{(1+q)^2} \bigg]^{1/5} M,
\end{equation}
where $M=M_1+M2$ is the total mass of the binary and $q=M_2/M_1$ is the mass ratio. 
The observed mock lightcurve is then a superposition of the chirp signal $S_{\rm chirp}$, the DRW realization $S_{\rm DRW}$, the mean magnitude of the observed lightcurve  ($m_i$) and the observed photometric uncertainty ($\epsilon_i$), expressed as the following: 
\begin{equation}
 S_{\rm bin}(t_i)=m_i+S_{\rm DRW}(t_i)+S_{\rm chirp}(t_i)+\epsilon_i,
 \label{eq:binary_lc}
\end{equation}
where $t_i$ are the actual PTF timestamps.

The injected initial periods are $P_{\rm inj}=\{1/12,1/4,1/2,1,3\}$ yr, and the signal-to-noise ratio (SNR) is defined as $A/\sigma$ with values 1, 3, and 5. These values are likely optimistic: realistic LSST-like simulations of SMBHB lightcurves find relatively weak periodic signals, with more than half of the simulated binaries having $\mathrm{SNR}\lesssim1$ \citep{Davies2026}.  The SNR$=$1 suite may therefore be the most representative of the expected signal strength, while the recovery and true-positive rates at SNR=3 and 5 may reflect upper limits on the sensitivity to realistic binaries. The injected chirps are intentionally chosen for slow-evolving binaries with the fiducial time-to-merger $t_m\simeq10^4$ yr.  Based on mass and redshift measurements of the PTF quasars \citep{Lin2026}, for a typical PTF-observed quasar with a $10^9\Msun$ primary, mass ratio $q=0.1$, redshift $z=2$, and observed orbital period of 3 yr, the corresponding $\dot f$ is of order $4.0\times 10^{-4}\ {\rm nHz\,yr^{-1}}$. So the frequency shift over a four-year PTF baseline is therefore negligible. This is useful for testing whether the fitting algorithm invents a chirp. Additionally, the injections cannot be used to claim a measurement of a physically large $\dot f$. In the PTF sample size, systems with larger $\dot{f}$ are generally expected to be rare as their rates drop with time-to-merger $t_m \propto f/\dot{f}$. 

We emphasize that the injected periods and SNRs are fixed, discrete values rather than draws from continuous population distributions. The recovery statistics, ROC curves, and thresholds derived from them in \S~\ref{sec:results_inj} therefore apply to this grid of $(P_{\rm inj}, {\rm SNR})$ combinations. They identify the regimes in which PTF is sensitive, but they should not be interpreted as population-averaged detection efficiencies, and generalizing them to a real binary population, with a continuous distribution of periods, amplitudes, and noise levels, requires care.

\begin{figure}
    \centering
    \includegraphics[width=\columnwidth]{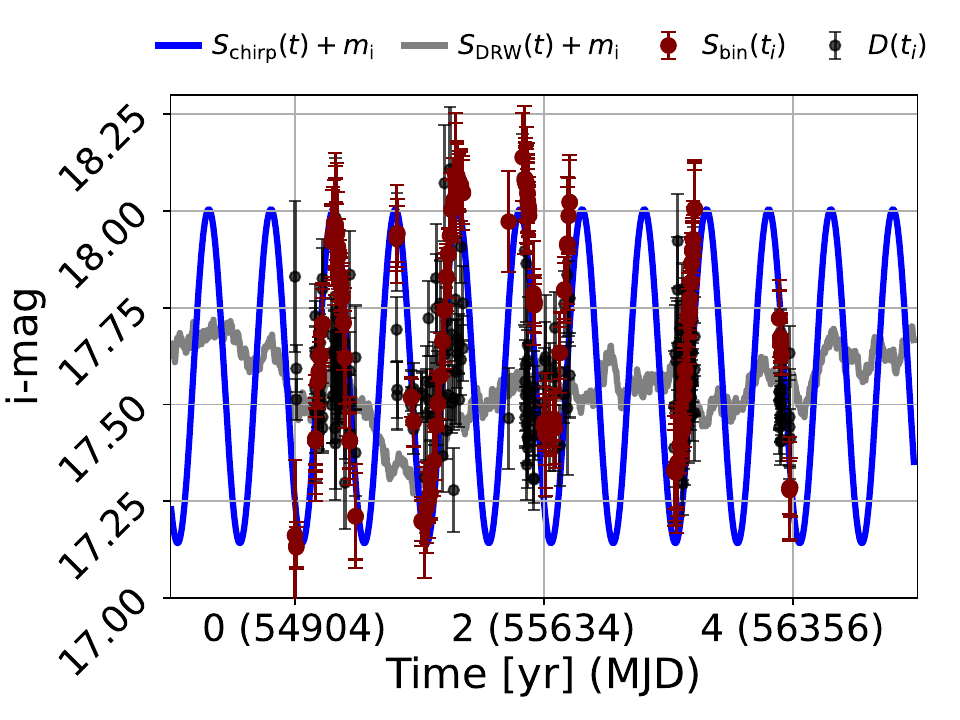}\\
    \includegraphics[width=\columnwidth]{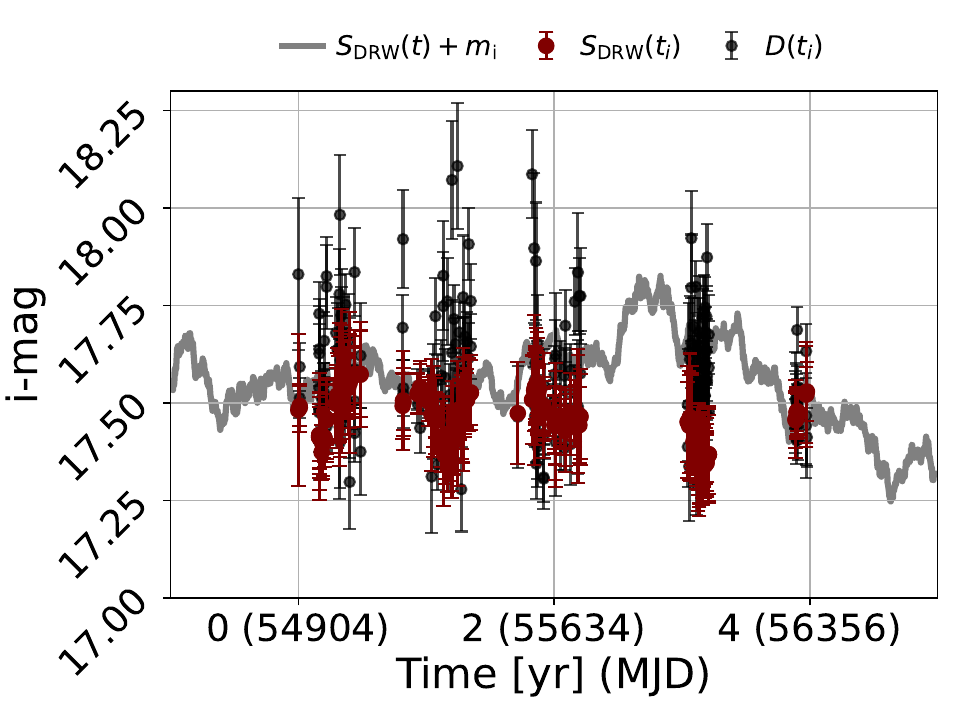}
    \caption{Example PTF-matched simulations.  The upper panel shows a chirp plus DRW realization, with parameters $P_{\rm inj}=6$ m, SNR$=A/\sigma=3$, chirp rate $f/\dot{f}\sim 10^4$ yr, $\sigma_{\rm DRW}=0.14$ and observed $\tau_{\rm DRW}=470$ d. The lower panel shows a DRW-only realization.  The simulated points (red) use the observed timestamps and photometric uncertainties of a PTF lightcurve. We show the theoretical chirp model (blue curve), DRW model (grey curves) and real observed points (black points) for reference. }
    \label{fig:sim-lc}
\end{figure}

Figure~\ref{fig:sim-lc} shows the simulated lightcurve (red points) with (i) a DRW-only realization sampled at the PTF epochs (lower panel), and (ii) a periodic component plus DRW noise sampled at the same epochs (upper panel). We show the real PTF observations in black for reference. The blue curve in the upper panel shows the deterministic chirp model with injected period $P_{\rm inj}=6$ m and signal-to-noise ratio SNR=3. The gray curves in both upper and lower panels are stochastic DRW realizations with parameters $\sigma=0.14$ and observed $\tau\approx 470$ d (a different realization in each lightcurve using the same parameters).  Both lightcurves are centered at an average $i-$band magnitude of $\sim 17.4$. Figure~\ref{fig:mi_sigma}  shows that the simulated populations occupy the same broad mean-magnitude ($m_i$) and variability-amplitude ($\sigma$) region as the full PTF sample; the simulated binary population (black contour) and simulated DRW population (red contour) encloses, and therefore is representative of, the entire PTF population (blue gradient). Using these properties we generate 15 binary suites (with different combinations of 5 $P_{\rm inj}$ and 3 SNR values), each containing 500 lightcurves, plus one common set of 5000 DRW-only lightcurves.

\section{Bayesian model and detection statistics}
\label{sec:bayes}

We fit a deterministic chirp model, which contains five parameters---$A$, $f$, $\dot f$, $\mu$, and $\phi_0$---and two DRW parameters, $\sigma$ and $\tau$.  We use the frequency-comb sampling strategy of \citet{Xin2026} so that the posterior can explore separated period solutions rather than becoming trapped in local modes. 
The likelihood is highly multimodal in $f$ and $\dot f$, with a global maximum at the true value and weaker local maxima around it (sidebands) that can trap the sampler. We therefore sample on a ``frequency comb'' whose grid spacing matches the separation of these sidebands. The widths of the bands are fixed at $\Delta\omega \approx 7.73/T$ for the periodic signal and $\Delta \dot\omega \approx 15.1/T^2$ for the chirp, where $T$ is the lightcurve baseline.  These spacings depend {\it only} on $T$, not on the injected period, amplitude or noise level; see the appendices of \citet{Xin2026} for the derivation and the sampling strategy.
Unlike the injection-calibrated priors used in that work, the frequency and chirp priors here are fixed and broad for all seven parameters, as summarized in Table~\ref{tab:priors}. We do not assume knowledge of the injected values and the prior widths are not dependent on those either. The period prior covers approximately 1 week -- 5 yr, corresponding to frequency priors $6.3 \times 10^{-9} \ {\rm Hz}\lesssim f \lesssim 1.7 \times 10^{-6} \ {\rm Hz}$. Our chirp prior is $0<\dot{f}\lesssim 10^{-10} \  {\rm Hz~yr^{-1}}$, sufficiently covering minimal frequency drifts to stationary. The remaining priors are broad versions of those in \citet{Xin2026}.

\begin{table*}[tb]
\centering
\caption{Prior distributions for all seven sampled quantities. $\mathcal{N}(x,y)$ is a normal with mean $x$ and variance $y$; $\mathcal{U}(x,y)$ is a uniform distribution between $x$ and $y$, $\mathcal{N}_{[\,0,\infty)}(x,y)$ is a normal distribution truncated to the positive half-line, and $\mathcal{U}\{j,k\}$ is a discrete uniform distribution over the integers from $j$ to $k$, inclusive. $a$ and $b$ are linear quadratures associated with the signal amplitude $A$ and phase $\phi$ by $a=A~\cos(\phi)$ and $b=A~\sin(\phi)$. 
}
\label{tab:priors}
\begin{tabular}{lll}
\hline
\textbf{Parameter} & \textbf{Prior Distribution} & \textbf{Definitions} \\
\hline
$2\pi f_{0}$
    & $\displaystyle \mathcal{N}_{[\,0,\infty)}\bigl(2\pi f_{\min},\,\Delta (2\pi f)^{2}\bigr)$
    & $2\pi f_{\min}=\text{min. frequency},\; \Delta (2\pi f) = \text{grid spacing}$ \\[6pt]
$2\pi\dot{f}_{0}$
    & $\displaystyle \mathcal{N}_{[\,0,\infty)}\bigl(2\pi\dot{f}_{\min},\,\Delta (2\pi\dot{f})^{2}\bigr)$
    & $2\pi\dot{f}_{\min} = \text{min. freq. deriv.},\; \Delta(2\pi\dot{f}) = \text{grid spacing}$ \\[6pt]
$\log\sigma$
    & $\displaystyle \mathcal{N}\bigl(\log\sigma_{y},\,4\bigr)$
    & $\sigma_{y} = \mathrm{std}(y)=$ lightcurve standard deviation\\[6pt]
$\log\tau$
    & $\displaystyle \mathcal{U}\bigl(\log \Delta t,\,\log T\bigr)$
    & $\Delta t = \text{median cadence},\; T = \text{total span}$ \\[6pt]
$m_{i}$
    & $\displaystyle \mathcal{N}\bigl(\mu_{y},\,\sigma_{y}^{2}\bigr)$
    & $\mu_{y} = \mathrm{mean}(y),\; \sigma_{y} = \mathrm{std}(y)$ \\[6pt]
$a$
    & $\displaystyle \mathcal{N}\bigl(0,\,\sigma_{y}^{2}\bigr)$
    & $\sigma_{y} = \mathrm{std}(y)$ \\[6pt]
$b$
    & $\displaystyle \mathcal{N}\bigl(0,\,\sigma_{y}^{2}\bigr)$
    & $\sigma_{y} = \mathrm{std}(y)$ \\
 \hline
\end{tabular}
\end{table*}

For each posterior parameter $\theta_j$, we summarize the evidence for a nonzero positive component with
\begin{equation}
    z_j=\frac{\mu_j}{\sigma_j},
    \label{eq:zscore}
\end{equation}
where $\mu_j$ and $\sigma_j$ are the posterior mean and standard deviation.  We focus on $z_A$, $z_f$, and $z_{\dot f}$ in our analysis. A fiducial threshold $z_{\rm A,th}\geq5$ is used as a ``detection" statistic for a nonzero periodic component (however, not detection of chirp behavior). A chirp claim also needs significant evidence for $\dot f$ and consistency across any independent time baselines. 
We calibrate this threshold on the injection simulations of \S~\ref{sec:roc}, using the receiver operating characteristic (ROC) curves and the $z_A$--$z_f$ distributions of the DRW-only population, rather than fixing it a priori.
For the injections, we derive true-positive rate from the binary population, 
\begin{equation}
 {\rm TPR}=\frac{N_{\rm bin}(z_A\geq z_{A,\rm th})}{N_{\rm bin,tot}},
 \label{eq:tpr}
\end{equation}
and false-positive rate from DRW-only population
\begin{equation}
 {\rm FPR}=\frac{N_{\rm DRW}(z_A\geq z_{A,\rm th})}{N_{\rm DRW,tot}}.
 \label{eq:fpr}
\end{equation}
We later demonstrate the trade-off between these two values for different simulated populations, using the receiver-operating-characteristic (ROC) curve which shows the TPR and FPR against amplitude statistics, $z_{\rm A,th}$. We also explore joint cuts on $z_A$, $z_f$, and $z_{\dot f}$, because a high amplitude statistic can be generated by smooth stochastic variability without identifying a frequency and/or its derivative. As a check on parameter recovery, the representative injection suite with $P_{\rm inj}=6$ month and SNR=5 has posterior dispersions, measured against the truths, below 10\% for $\sim$95.0\% of recovered amplitudes and $\sim$99.2\% of recovered frequencies.  For a posterior mean close to the truth, a fractional width below 10\% corresponds to $z=\mu/\sigma>10$, well above the threshold of 5. Note that these are recovery statistics for injected signals, not false-alarm probabilities for real quasar observations.

\begin{figure*}
    \centering
    \includegraphics[width=\columnwidth]{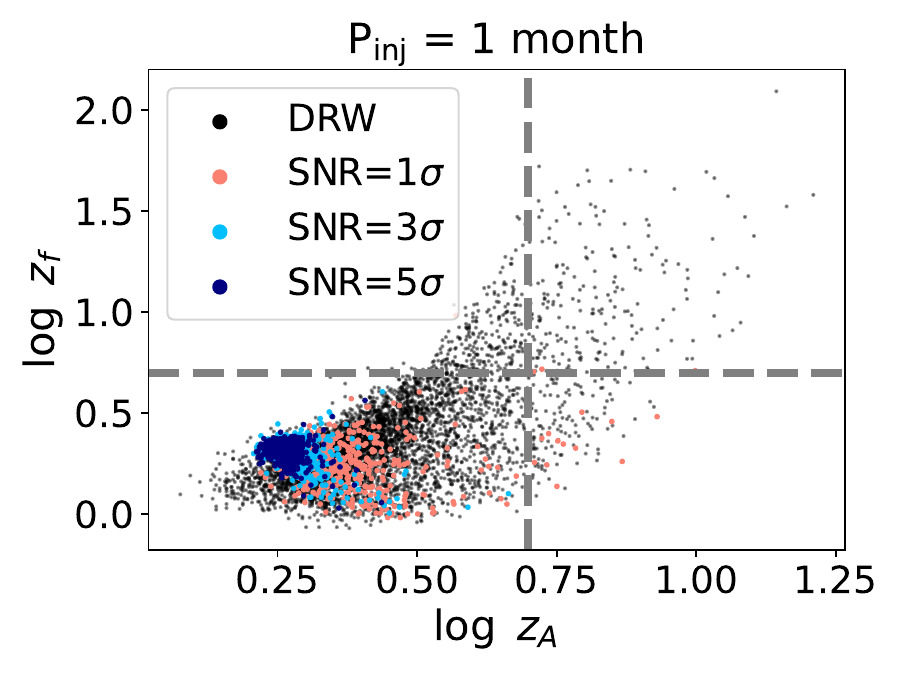}
    \includegraphics[width=\columnwidth]{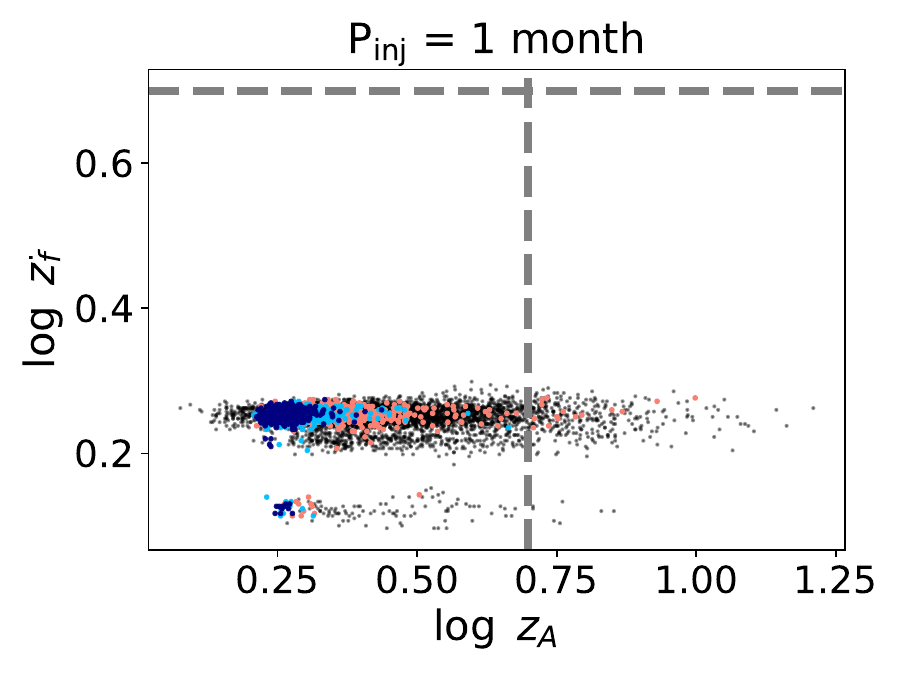} \\ 
    \includegraphics[width=\columnwidth]{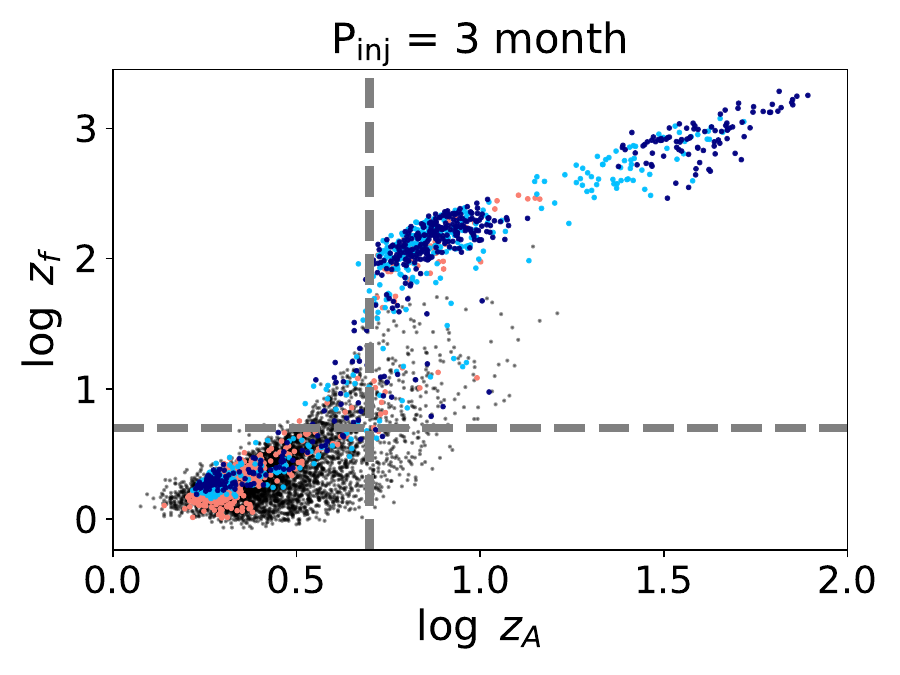}
    \includegraphics[width=\columnwidth]{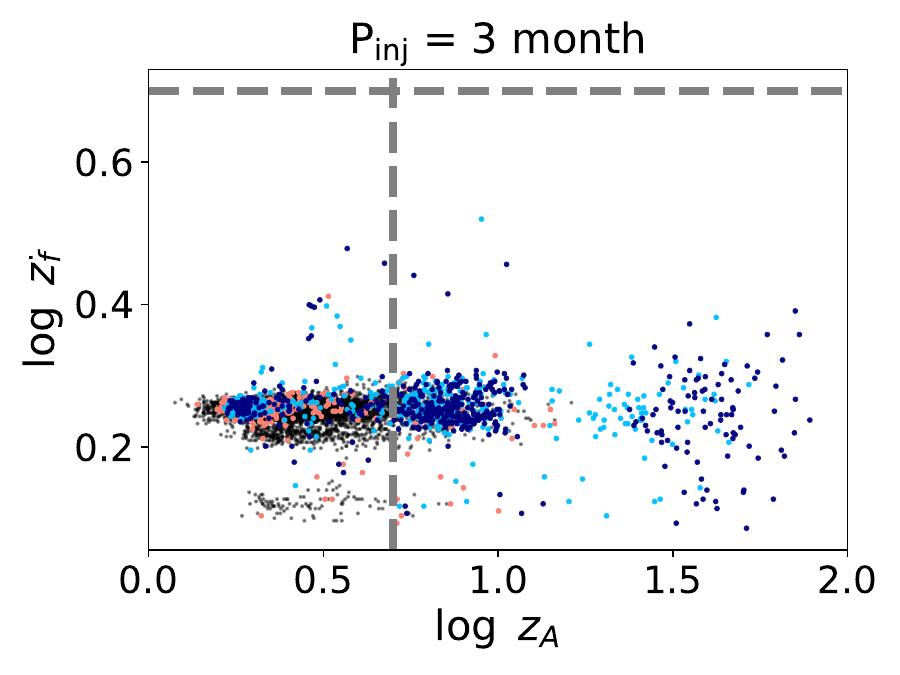} \\
    \includegraphics[width=\columnwidth]{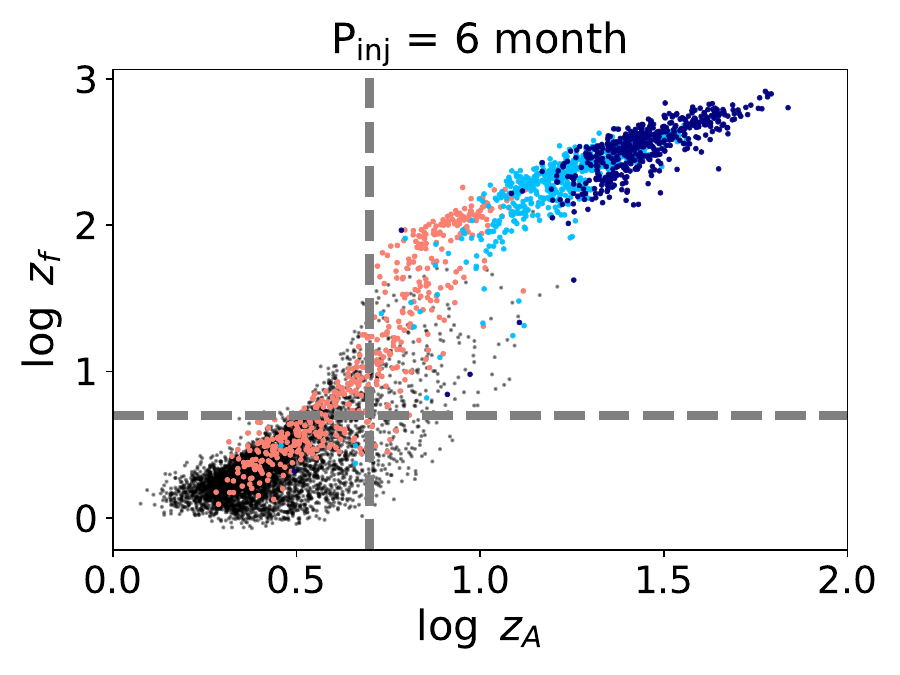}
    \includegraphics[width=\columnwidth]{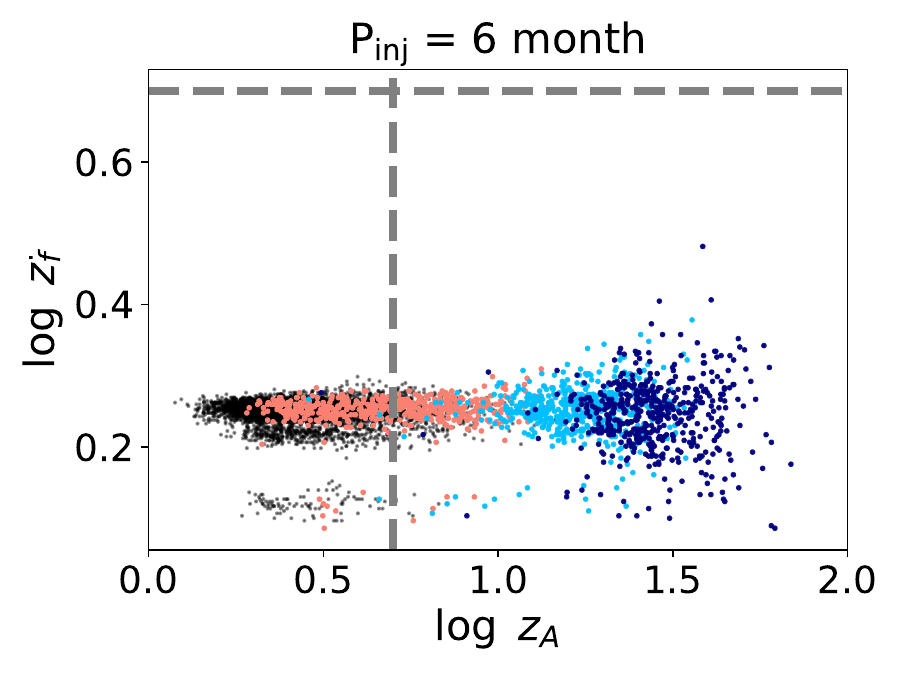} 
    \caption{Posterior statistics for injected periods of 1, 3, and 6 months, and SNR$=$1,3 and 5 (the colored populations each consisting of 500 lightcurves). We show the common DRW-injected population consisting of 5000 pure DRW lightcurves in black. The left-hand panels show amplitude versus orbital-frequency significance ($z_A$ versus $z_f$), while the right-hand panels show amplitude versus frequency-derivative significance ($z_A$ versus $z_{\dot{f}}$).  The dashed lines mark $z=5$ in the logarithmic axes. }
    \label{fig:zA_short_p}
\end{figure*}

\begin{figure*}
    \centering
    \includegraphics[width=\columnwidth]{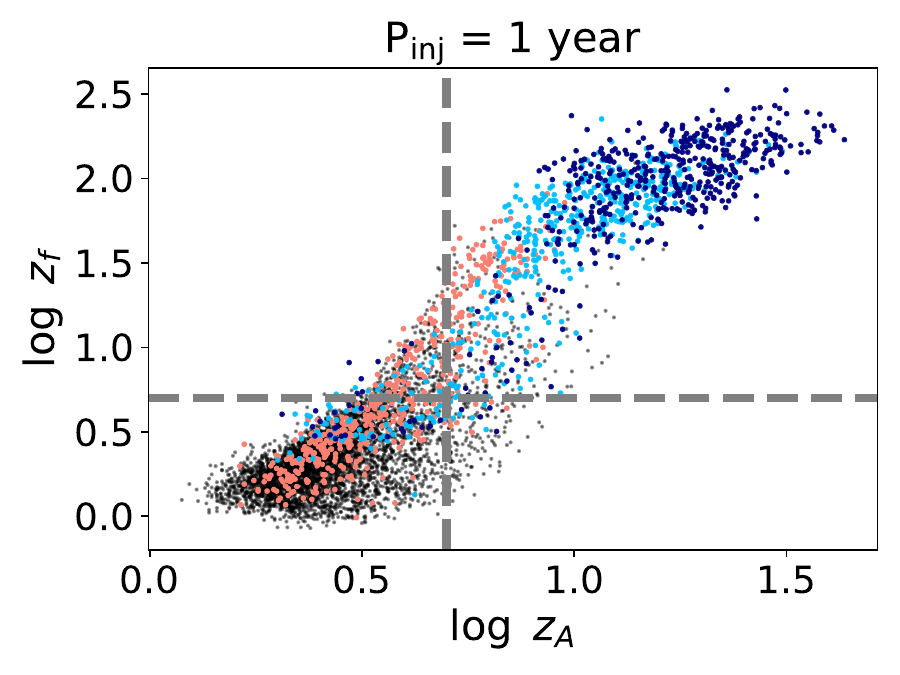}
    \includegraphics[width=\columnwidth]{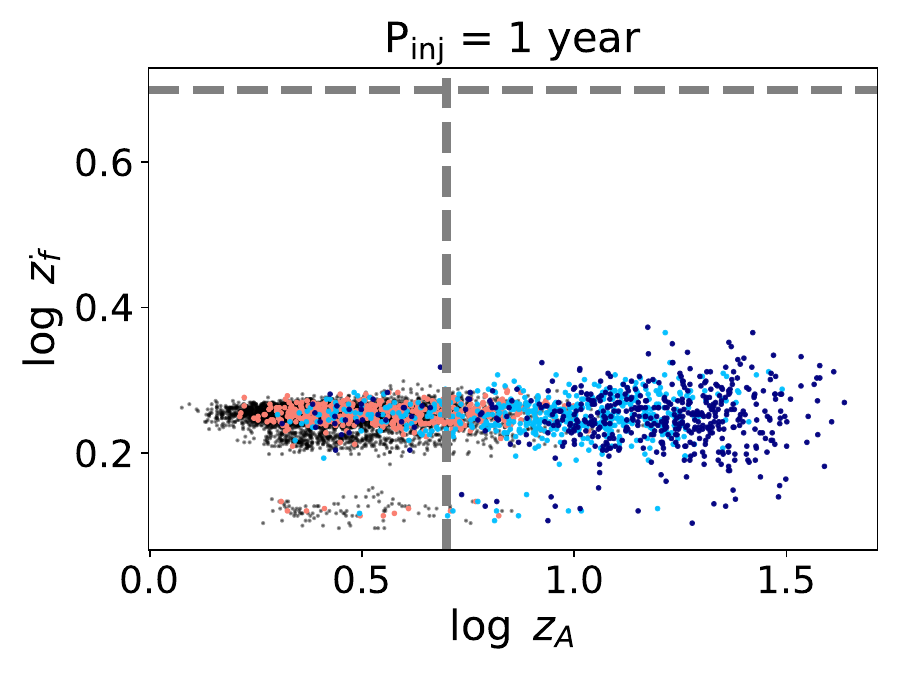} \\
    \includegraphics[width=\columnwidth]{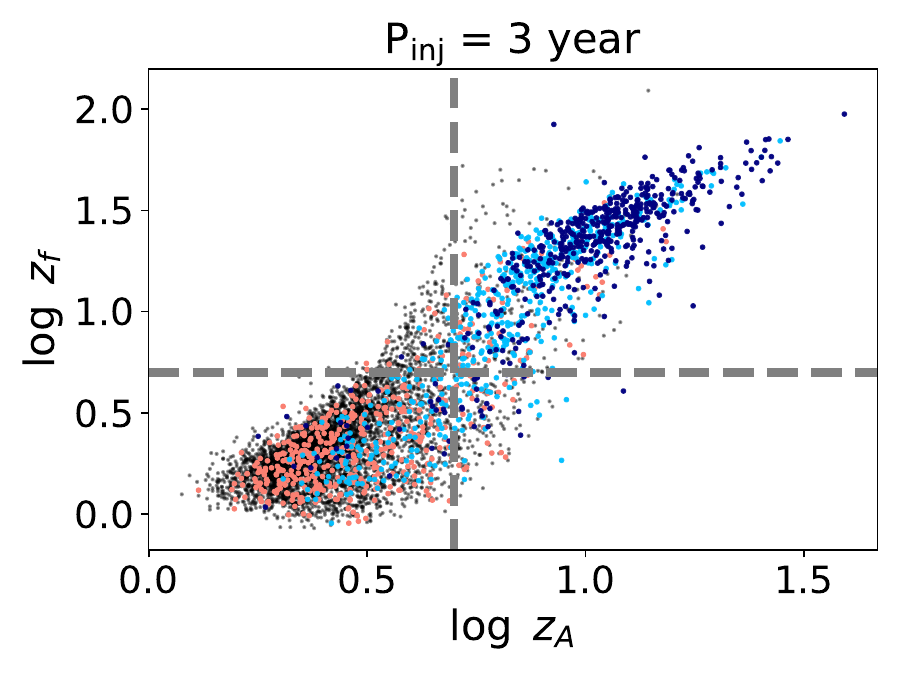}
    \includegraphics[width=\columnwidth]{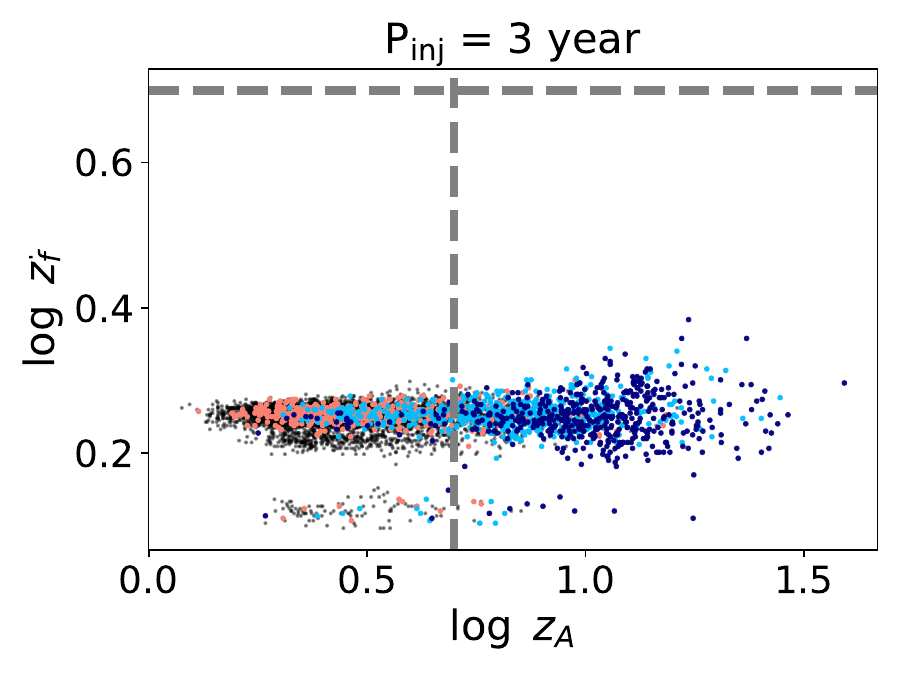} \\
    \caption{Same statistics as Figure~\ref{fig:zA_short_p} for injected periods of 1 and 3 yr.  Longer periods provide fewer observed cycles, but their amplitude--frequency separation can still be strong when the injected signal is large.  The right-hand panels remain broadly consistent with weak or absent information about $\dot f$.}
    \label{fig:zA_long_P}
\end{figure*}

\section{Results from injections} \label{sec:results_inj}
\subsection{Amplitude and frequency}
\label{sec:amp_freq}
We first ask how well the injected periodic signals are separated from DRW noise in terms of amplitude and frequency significance.
The left-hand panels of Figures~\ref{fig:zA_short_p} and \ref{fig:zA_long_P} show the expected separation between injected binary signals (colored populations) and DRW realizations (black populations).  At fixed SNR, the colored populations move toward larger $z_A$ and $z_f$ as the periodic component becomes easier to detect. The best parameter measurement is obtained for periods of roughly three months to one year: the lightcurve contains several cycles, but the period is not so short that the seasonal window function dominates (see discussion in \S~\ref{sec:aliasing}). Increasing the signal-to-noise ratio from 1 to 5 improves both the recovery of the amplitude and the separation from the DRW population. This finding is consistent with results presented in \cite{Xin2026}. 

The same panels also show why the amplitude--frequency plane is not enough for a chirp claim.  Black DRW points extend into the region with $z_A>5$ and $z_f>5$, especially for periods with several apparent cycles.  A stationary DRW realization is smooth on timescales shorter than its correlation time, so a finite segment can look like a sinusoid. This has been shown previously by \cite{Vaughan2016,Zhu2020,Liu2019}, against the periodicity claim on binary candidate PG1302-102 \citep{Graham2015b,DOrazio2015,Xin2020}. The DRW model on shorter-timescale can therefore mimic periodic variability and a nonzero amplitude. This is a periodicity-like false alarm (false positive), and it is the source of the black `tail', i.e. points with high $z-$scores, in the left-hand side panels. 
The DRW-only simulations therefore calibrate our expectation of false positives at a given threshold, which we also compare with the real data in \S~\ref{sec:chirp_data}.
\subsection{Chirp measurement}
\label{sec:chirp_rate}

The right-hand panels of Figures~\ref{fig:zA_short_p} and \ref{fig:zA_long_P} tell a different story.  The DRW points remain concentrated at low $z_{\dot f}$ and do not form a corresponding population above the $z_{\dot f}=5$ threshold.  The injected populations also remain close to the prior in $\dot f$ because the chosen chirps evolve too slowly over the PTF baseline.  Thus, at PTF quality, a DRW can mimic a periodic signal for a few cycles (see $z_A$ and $z_f$ statistics), and a chirp model can fit those cycles, but the DRW does not generate a statistically significant frequency chirp.  The distinction is important: a good fit to two or three cycles of a chirp signal is evidence for a flexible periodic component; however, it is not evidence that the source is undergoing measurable GW-driven inspiral. The latter can only be confidently obtained when more than $\sim 20$ cycles are observed \citep{Xin2026}. This result is similar to the null-signal template analysis presented in \cite{Robnik2024}, showing that a null-signal template with changing period can rule out DRW variability, while it is not sufficient to identify periodic signals. 
This interpretation also explains the different behavior at short and long injected periods.  Short periods can be aliased by the seasonal gaps, while long periods have too few cycles to determine a correct frequency derivative.  The most favorable regime for $A$ and $f$ is therefore not the same as a regime in which $\dot f$ is measurable. Because these criteria are understood using injected lightcurves, we emphasize the importance of such practice when performing searches.

\begin{figure}
    \centering
    \includegraphics[width=0.9\columnwidth]{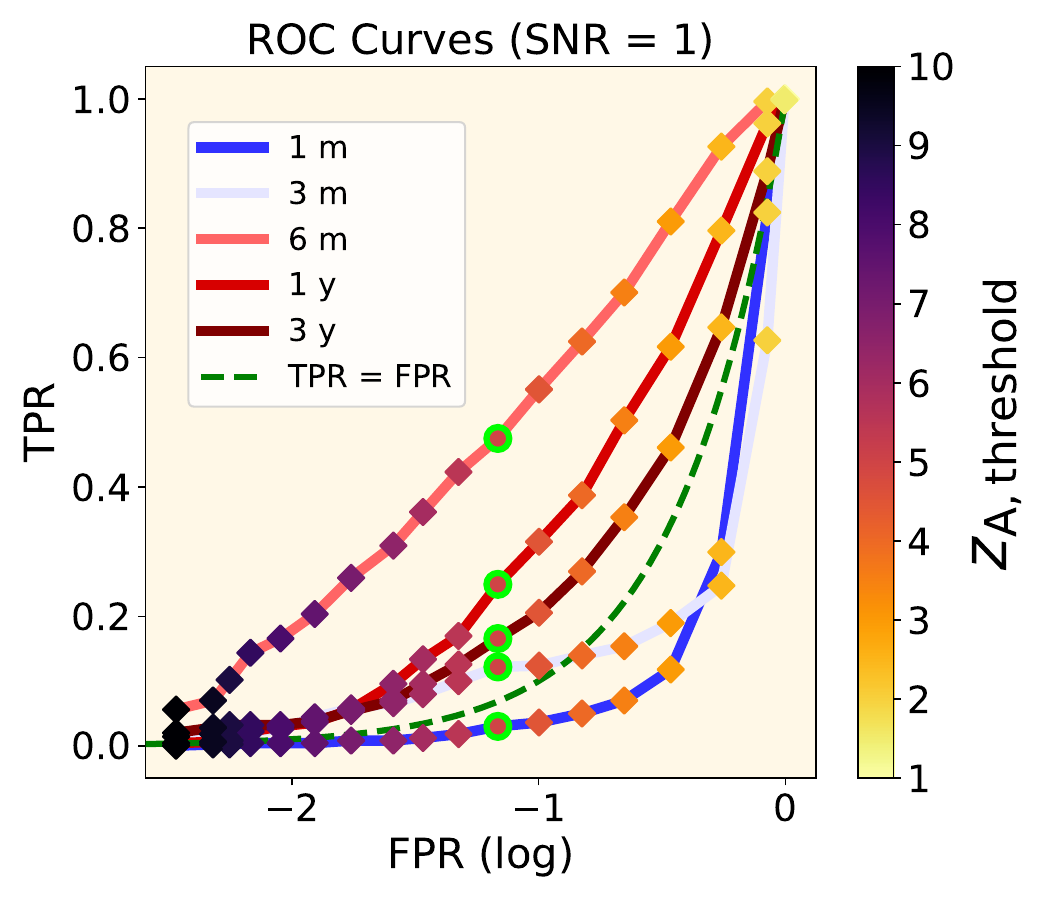} \\
    \includegraphics[width=0.9\columnwidth]{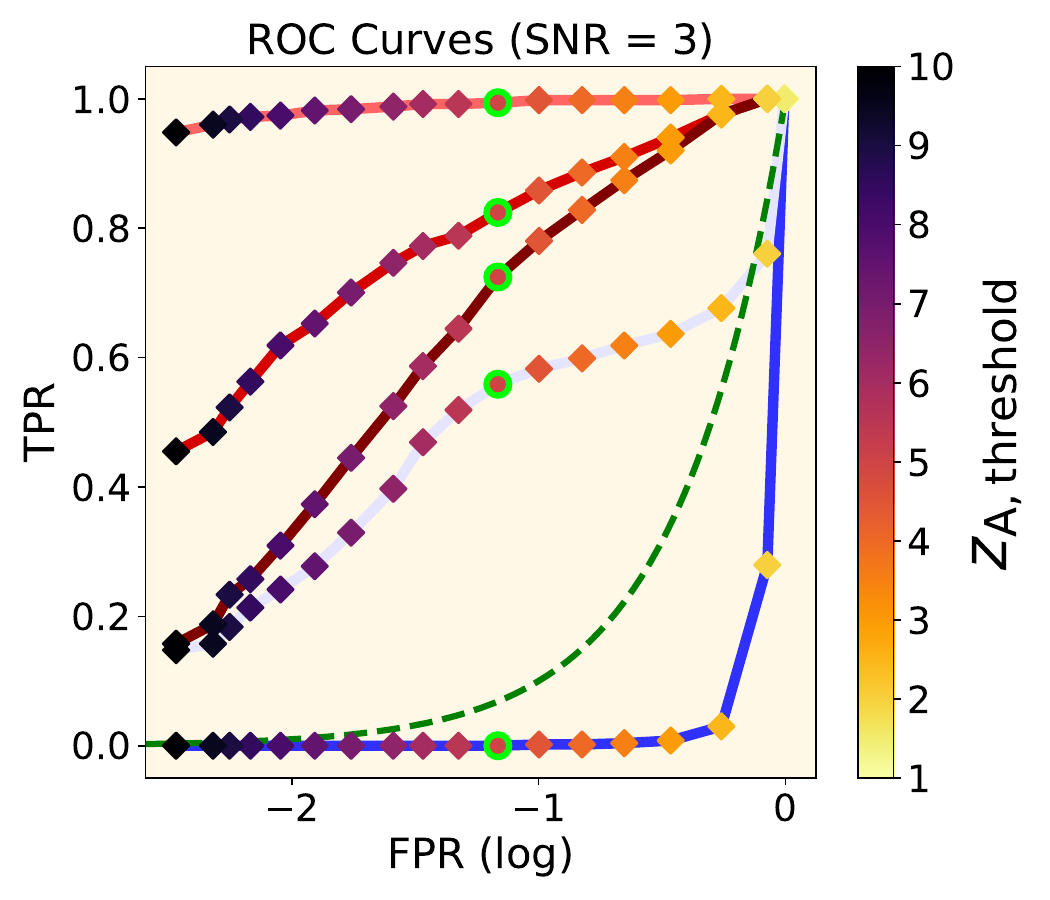} \\
    \includegraphics[width=0.9\columnwidth]{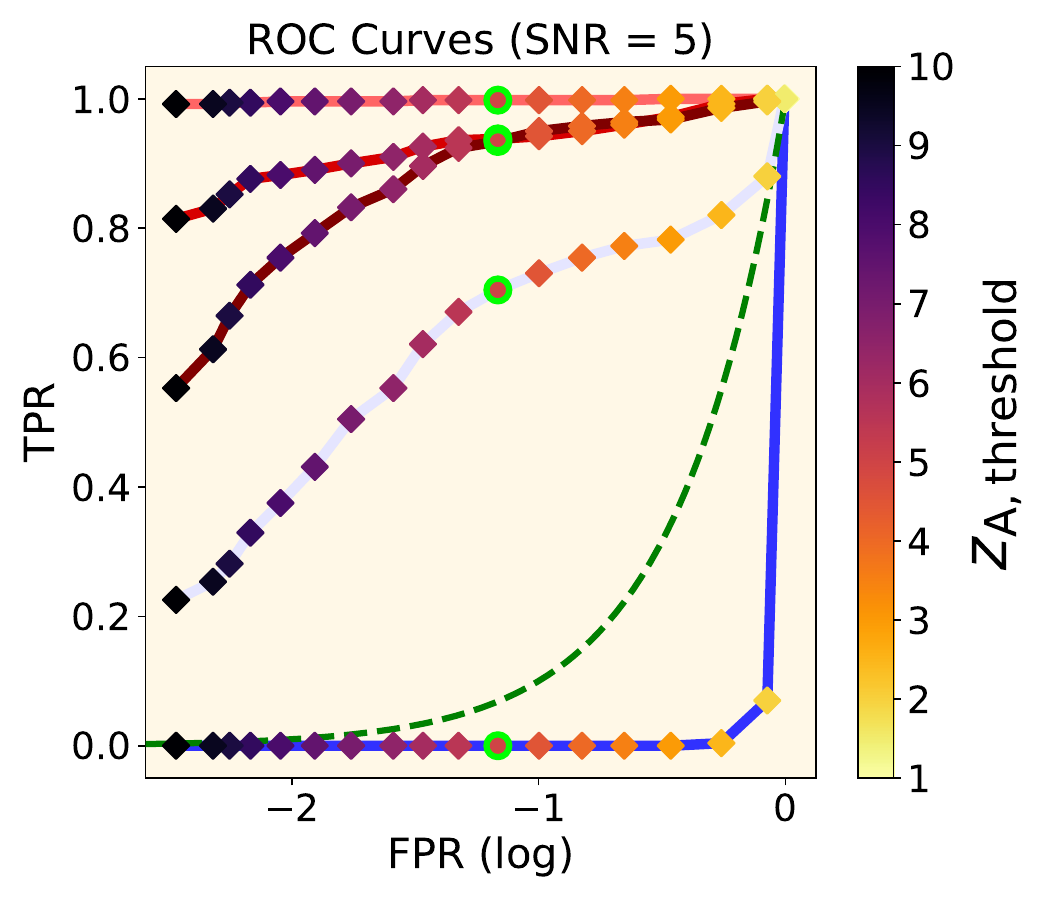} 
    \caption{ROC curves for SNR=1, 3, and 5.  Curves are shown for each injected period (see legend of upper panel) and for amplitude thresholds $z_{\rm A,threshold}$ from 1 to 10.  Stronger signals are more readily separated from DRW variability, while the curves with different orbital periods show non-linear dependence and are survey-specific. In this exercise, $P_{\rm inj}$ between 3 m to 1 yr yield the highest posterior statistics. We show the line TPR=FPR in dashed green, corresponding to the statistics of random guess. We also circle our fiducial threshold 5 in light green for reference. }
    \label{fig:roc}
\end{figure}

\subsection{Detection threshold} \label{sec:roc}
Next, we estimate the trade-off between true positive and false positive rates for a range of detection thresholds $z_{j,\rm th}$, where $j$ can be any parameter recoverable. This is summarized in the ROC curves, shown in
Figure~\ref{fig:roc}. 
Here, we show the FPR versus the TPR as a function of the amplitude threshold $z_A$. The highest true-positive rates occur for strong signals and periods of six months to one year. At SNR=1, the injected component is comparable to the DRW amplitude and the two populations overlap substantially, seen also in Figures~\ref{fig:zA_short_p} and \ref{fig:zA_long_P}. At SNR=3--5, the amplitude--frequency signal is much easier to recover.
%

We adopt $z_{\rm A,th}=5$ as the PTF threshold based on the ROC curves (Figure~\ref{fig:roc}) and on the $z_A$--$z_f$ distributions (Figures~\ref{fig:zA_short_p} and \ref{fig:zA_long_P}). Lowering the threshold raises the true-positive rate, but it also admits a  growing fraction of false positives; raising it removes more of that tail, but only by sacrificing the weaker injected signals. 
We therefore select lightcurves with both $z_A\geq5$ and $z_f\geq5$, because a high amplitude statistic alone can arise from smooth stochastic
variability without a well-identified frequency.
For the real data, we additionally require more than two observed cycles. These cuts define the thresholds applied to the full PTF sample in \S~\ref{sec:chirp_data}.

\subsection{PTF window function}
\label{sec:aliasing}

\begin{figure}
    \centering
    \includegraphics[width=0.9\columnwidth]{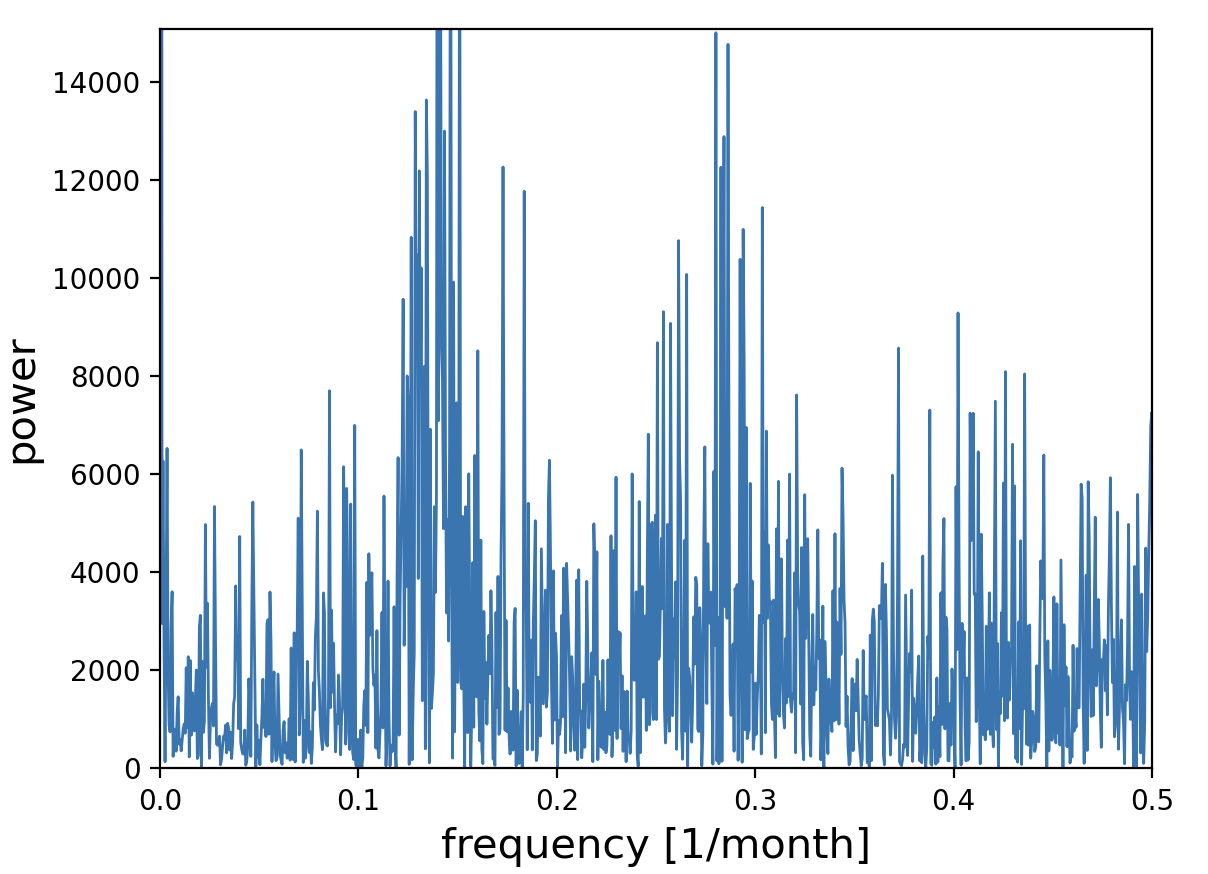}
    \caption{Window-function power for the 500 representative PTF time samplings.  Peaks generated by the cadence and seasonal gaps can alias short-period signals and explain the reduced recovery at the shortest injected periods.}
    \label{fig:window-function}
\end{figure}
In this section we explore why the signal recovery degrades at the shortest injected periods (\S~\ref{sec:amp_freq}) using the PTF window function.

The efficacy of a period search depends on the sampling pattern as well as on the signal and the intrinsic noise.  Figure~\ref{fig:window-function} shows the Fourier power associated with gaps in the 500 representative PTF time samplings.  The prominent window peaks indicate that a real periodic signal can be redistributed among aliases, peaking around $\sim 2.4$ months, $3.4$ months and $8.3$ months. These mark periodicities imprinted by the sampling.  In a Fourier-based search, the power spectrum of a periodic signal is the convolution of its true frequency with this window function \citep{VanderPlas2018}, producing aliases offset from the true period. On the other hand, a smooth stochastic fluctuation can be projected onto a preferred period due to alias.  This aliasing effect is caused by a combination of solar and lunar cycles, and it is the strongest for the shortest periods in our grid, especially when $P\lesssim 3$ months. 
At short periods, residual periodic systematics in the photometric calibration, such as lunar-phase-dependent offsets, can also contribute. \citep{Horowicz2026}
%
We emphasize, however, that our likelihood-based method is not Fourier based, so it does not suffer from the same aliases, but it gives us a qualitative guide. Instead the injections, which use the observed timestamps, test the recovery directly.

\section{Search in the real PTF lightcurves}
\label{sec:chirp_data}

We next apply the Bayesian algorithm with the seven-parameter model and the same priors to all 35,383 PTF quasar lightcurves.
After employing the Bayesian pipeline, we retain a total of 69 sources with both $z_A\geq5$ and $z_f\geq5$, with 33 of those having more than two observed cycles. None of these 33 selected candidates is in the candidate list from \cite{Charisi2016}. 
We then inspect their fitted periods, SNR, $z_f$, and $z_{\dot f}$ and coherence of their best-fit chirp model with extended baselines and observations from the ASAN-SN and the ZTF surveys. The extension leaves no candidate surviving; we discuss this in details in the next few sections. The selection is intentionally described as an apparent-chirp selection: the amplitude and cycle cuts identify lightcurves that a chirp model can fit well, but the simulations show that they do not establish a measurable chirp rate ($\dot{f}$). The thresholds applied here, $z_A\geq5$ and $z_f\geq5$ together with more than two observed cycles, are those defined from the simulations in \S~\ref{sec:roc}.

\subsection{Empirical rates}
\label{sec:rates}

In the real PTF search, applying this threshold together with the requirement of more than two observed cycles produces $\mathcal{N}_{\rm obs}$ apparent multi-cycle chirp-model fits among $\mathcal{N}_{\rm tot}=$35,383 quasars. 
Let $\mathcal{N}_{\rm obs,FC}$ be the number of these selected sources that are false chirps, i.e. that fail the baseline-extension test of \S~\ref{sec:baseline}.  We define the empirical rate as
%
\begin{equation}
 \mathcal{F}_{\rm obs}(z_j>z_{j,\rm th}) = \frac{\mathcal{N}_{\rm obs}(z_j>z_{j,\rm th})}{\mathcal{N}_{\rm tot}},
 \label{eq:obs_rate}
\end{equation}
and the observed false chirp rate as
\begin{equation}
 \mathcal{F}_{\rm obs,FC}(z_j>z_{j,\rm th}) = \frac{\mathcal{N}_{\rm obs,FC}(z_j>z_{j,\rm th})}{\mathcal{N}_{\rm tot}}.
 \label{eq:fc_rate}
\end{equation}
Or we alternatively state that ``$\sim x \ {\rm per}\ 10^4\ {\rm quasars}$" is the useful survey-scale metric for observed false-chirp signals in real AGN data for a statistical threshold $z_{j,\rm th}$ on parameter $j$. We use amplitude statistics $z_A$ as our screening method, and a fiducial threshold of $z_{\rm A,th}=5$ in binary selections (see \S~\ref{sec:chirp_data}). 
We compare this with the theoretical false alarm probability derived from pure DRWs, as follows
\begin{equation} \label{eq:drw_frp_rate}
    \mathcal{F}_{\rm DRW}(z_j>z_{j,\rm th})=\frac{\mathcal{N}_{\rm DRW}(z_j>z_{j,\rm th})}{\mathcal{N}_{\rm tot}}
\end{equation}
For $z_{A,\rm th}=5$, these are the summed points to the right of the dashed vertical lines in the black DRW population (in Fig.~\ref{fig:zA_short_p} and Fig.~\ref{fig:zA_long_P}).

\begin{figure}
    \centering
    \includegraphics[width=\columnwidth]{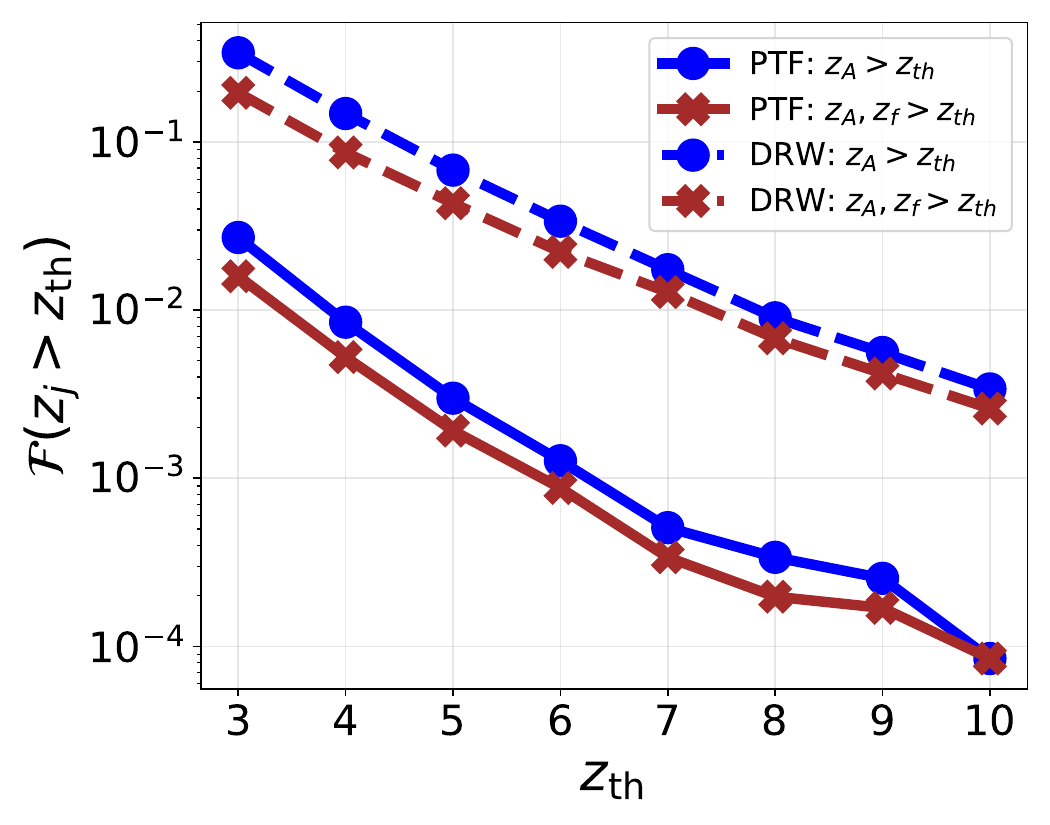}
    \caption{Number of sources satisfying the significance threshold as a function of \(z_{\mathrm{th}}\). The first curve counts sources with \(z_A > z_{\mathrm{th}}\); the second counts sources that additionally satisfy \(z_f > z_{\mathrm{th}}\). Counts are shown for thresholds from 3 to 10, with a logarithmic vertical axis. The number of sources decreases with increasing threshold, while applying both criteria yields counts no greater than applying the \(z_A\) criterion alone.}
    \label{fig:N_zth}
\end{figure}

In Figure~\ref{fig:N_zth}, we show the fraction of sources retained by requiring some detection threshold, $z_{\rm th}$ in both the PTF observations (solid lines) and DRW-only simulations (dashed curves). In other words, the solid lines show the yield of empirical rates in Equation~\ref{eq:obs_rate}, using criteria (i)
 $z_A>5$ (blue) and (ii) both $z_A>5$ and $z_f>5$ (dark red). The dashed lines show the false alarm rates based on the DRW simulations in Equation~\ref{eq:drw_frp_rate}, using the same set of criteria. We conclude that the number of sources mildly decreases with the addition of the second criterion $z_f>5$, in both observed chirp rates and DRW FARs.
Interestingly, fewer PTF sources pass the cuts than the DRW-only simulations predict when scaled to the full sample (dashed lines), meaning that the DRW overpredicts the number of detections. The observed detections are therefore less numerous than the expected DRW false positives, so these cuts alone do not distinguish periodic candidates from DRW variability; 
further evidence is needed to establish periodicity.

The left-hand panels of Figures~\ref{fig:zA_short_p} and \ref{fig:zA_long_P} show that a standard DRW produces many sources above the nominal $z=5$ lines. 
Scaling the DRW-only fraction to the full PTF sample (dashed lines in Figure~\ref{fig:N_zth}) predicts more such sources than are observed (for $3\leq z \leq 10$). This scaling assumes that the 5000 DRW lightcurves, drawn at random from the sample, are representative of the full sample. At the highest thresholds, however, both curves rest on few sources, so the comparison there is statistically weak.
Additionally, the right-hand panels show almost no significant DRW frequency derivatives, whereas the real search returns 33 lightcurves that a chirp model fits well over more than two cycles.  Therefore, 
\begin{equation}
 \mathcal{F}_{\rm obs} = \frac{33}{35,383}=9.3\times10^{-4}\simeq9.3\ {\rm per}\ 10^4\ {\rm quasars}, 
 \label{eq:empirical_rate}
\end{equation}
using the definition in Equation~\ref{eq:obs_rate}. 
%
However, all of the 33 sources show no consistent chirping signal with extended baselines and data in ASAS-SN and ZTF. We report more details about this analysis in the next section. 

\section{Baseline extension of the PTF candidates}
\label{sec:baseline}

In this section, we extend the baselines of the 33 selected candidates using ASAS-SN and ZTF data, test whether their best-fit chirp models remain valid, and explain why we conclude that they are false positives.

\subsection{Top PTF Candidates} \label{sec:candidates}

\begin{figure}
    \centering
    \includegraphics[width=\columnwidth]{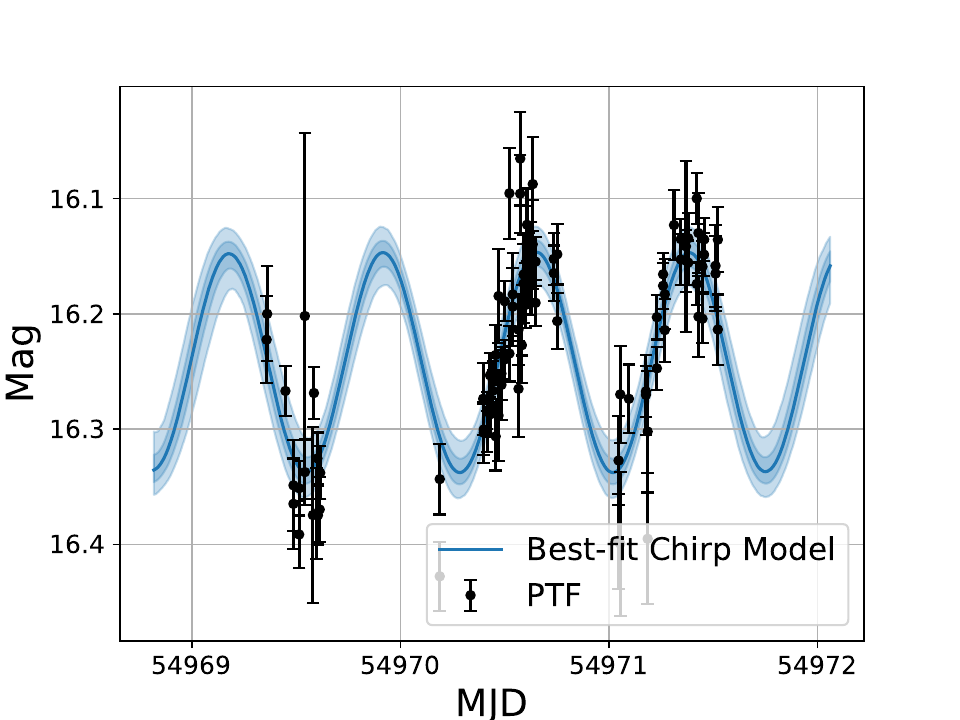} \\
    \includegraphics[width=\columnwidth]{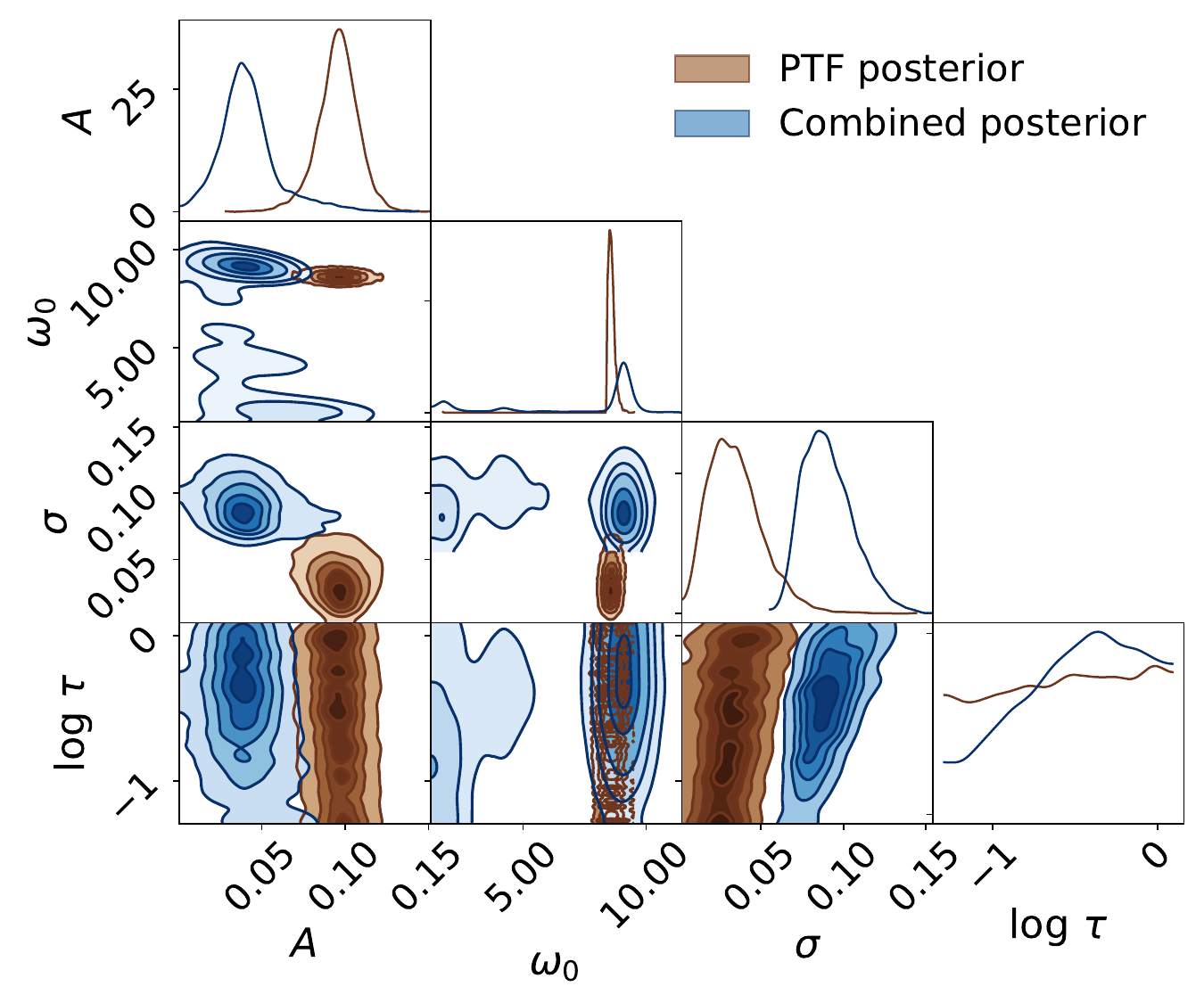}
    \caption{Representative PTF candidate, QSO \texttt{WISEA J163304.62+252704.5}. The PTF-only lightcurve (upper panel) is fit well by a smooth chirp model over a few cycles.  The corner plot (lower panel) compares the PTF-only posterior with the combined posterior after adding ASAS-SN and ZTF data, extending the baseline by approximately 13 yr.  The posterior shifts in both the deterministic and DRW parameters when the longer baseline is included.}
    \label{fig:PTF_candidate}
\end{figure}
Figure~\ref{fig:PTF_candidate} illustrates an example of the 33 selected sources, showing the posterior shifts in best-fit model as a longer baseline is added.  On the PTF-only baseline (shown in the upper panel), the deterministic component traces the observed lightcurve convincingly.  The $z-$score values are high in the PTF-only corner plot (lower panel), where $z_A=9.08$ and $z_f=66.7$. This quasar in fact yields the highest $z_A$ among the 33 selected sources.
%
For combined analyses, we bin each lightcurve in the same manner as the PTF data. We mean-centered the binned magnitudes separately for each survey. Measurements in ASAS-SN are taken from the \texttt{ASAS-SN Sky Patrol}\footnote{\texttt{ASAS-SN Sky Patrol v1.0}: \url{https://asas-sn.osu.edu/}.} \citep{Shappee2014,Kochanek2017} using the source coordinates, i.e. RA=248.2692917 and DEC=25.4512500. We use both V-band and g-band observations. We discard artifacts flagged by non-finite times, magnitudes or uncertainties, or non-positive uncertainties, as well as $5\sigma$ outliers (clipped about the median using the median absolute deviation, separately for each survey), before applying the Bayesian analysis. Then, we add the ZTF data found on the \texttt{ZTF Lightcurve API}\footnote{\texttt{ZTF Lightcurve API}: \url{https://irsa.ipac.caltech.edu/docs/program_interface/ztf_lightcurve_api.html}.} \citep{Masci2019,Bellm2019} using the sky position, and $r-$band data are obtained for best source with smallest separation from the input coordinates within a 1-arcsec radius. 
We notice that the ASAS-SN photometry is considerably noisier than both PTF and ZTF; its per-epoch scatter is the largest of the three surveys (see the broad ASAS-SN distributions in Figure~\ref{fig:chi2-hist-2}), so it carries little weight in the combined fit. The extended-baseline test is therefore driven mainly by the higher-quality ZTF data, and we do not expect our conclusions to depend on the ASAS-SN data.

Once ASAS-SN and ZTF measurements are added, the preferred amplitude and frequency move, and the combined posterior (blue contour) is inconsistent with the PTF-only measurements (brown contour).  The apparent signal therefore does not persist as a single phase-coherent model over the longer baseline.
The corner plot also gives a useful model-level interpretation.  Over only a few cycles, the chirp component is flexible enough to absorb part of the stochastic variability.  The inferred amplitude, frequency, DRW amplitude and timescale become correlated, which means that a larger deterministic component can reduce the amount of variability assigned to the DRW, while a different DRW realization can be accommodated by shifting the phase or frequency. Therefore, a visually good PTF-only fit and a high $z_A$ can coexist with a weak or shifted long-baseline posterior.  Overall, with the extended baseline, we cannot conclude that we have evidence of this candidate containing GW-driven chirp. Ultimately, all 33 PTF-selected quasars show inconsistent model parameters once extended baselines are added. We illustrate a few other interesting sources in Appendix~\ref{sec:other_lc}. 

\subsection{Fitting PTF with our chirp and noise model} \label{sec:fitting}
\begin{figure*}
    \centering
    \includegraphics[width=2\columnwidth]{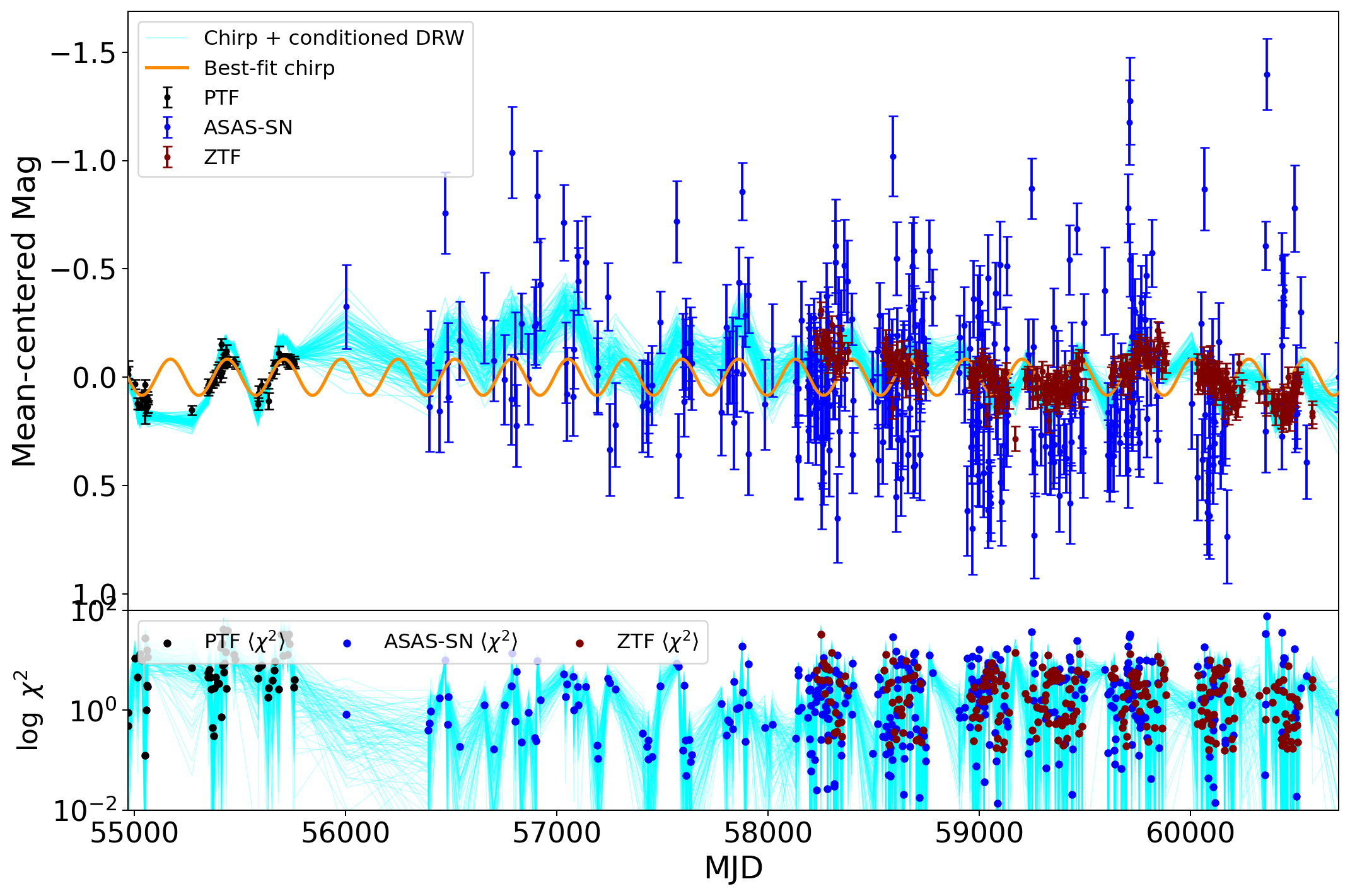}
    \caption{Upper panel: combined mean-centered lightcurve of the best PTF candidate, with PTF (black), ASAS-SN (V+g filters; blue), and ZTF (dark red) observations. The orange curve shows the best-fit chirp model, with $A=0.095$, $P_0=268~\mathrm{d}$, $\dot{f}\approx 0.19~\mathrm{nHz\,yr^{-1}}$, and $\phi/\pi=0.854$. The cyan curves show 100 DRW noise realizations conditioned on the observed data and added to the chirp model; the DRW parameters used in the model are $\sigma=0.032$ and $\tau=386~\mathrm{d}$. Lower panel: Logarithmic per-epoch $\chi^2$ contributions for the individual chirp-plus-DRW realizations (cyan); the black, blue, and dark-red points show the mean contribution at each epoch for PTF, ASAS-SN, and ZTF, respectively.}
    \label{fig:bestfit-chi2-drw}
\end{figure*}

For the top candidate, we assess whether adding the best-fit chirp component to the stochastic model fits the data in all three surveys better than a data-conditioned DRW alone. It is a model-comparison diagnostic that is independent of the posterior $z$-scores, and it is used here to help decide whether the apparent chirp is physically meaningful.
Specifically, for the top PTF candidate with the highest z-scores discussed in the previous section, we test the model fitting using a $\chi^2$ analysis on (i) the best-fit chirp model from PTF-only lightcurve plus 100 DRW lightcurves generated conditioned on all data points (orange curve and blue curves, respectively in Figure~\ref{fig:bestfit-chi2-drw}), and on (ii) the 100 conditioned-DRW realizations alone (green curves in Figure~\ref{fig:drw-chi2-conditioned}). We describe our method to generate data-conditioned DRW realizations in Appendix~\ref{sec:dc-drw}. The addition of ASAS-SN + ZTF data extends the baseline by approximately 13.5 years. We compute the $\chi^2$ values at each observational epoch between the data and (i) the chirp-plus-conditioned-DRW model, i.e., the lower model in Figure~\ref{fig:bestfit-chi2-drw}, and (ii) the data-conditioned-DRW only model, i.e., the lower model in Figure~\ref{fig:drw-chi2-conditioned}. We then show the normalized distribution of these $\chi^2$ in Figure~\ref{fig:chi2-hist-2}.


\begin{figure*}
    \centering
    \includegraphics[width=2\columnwidth]{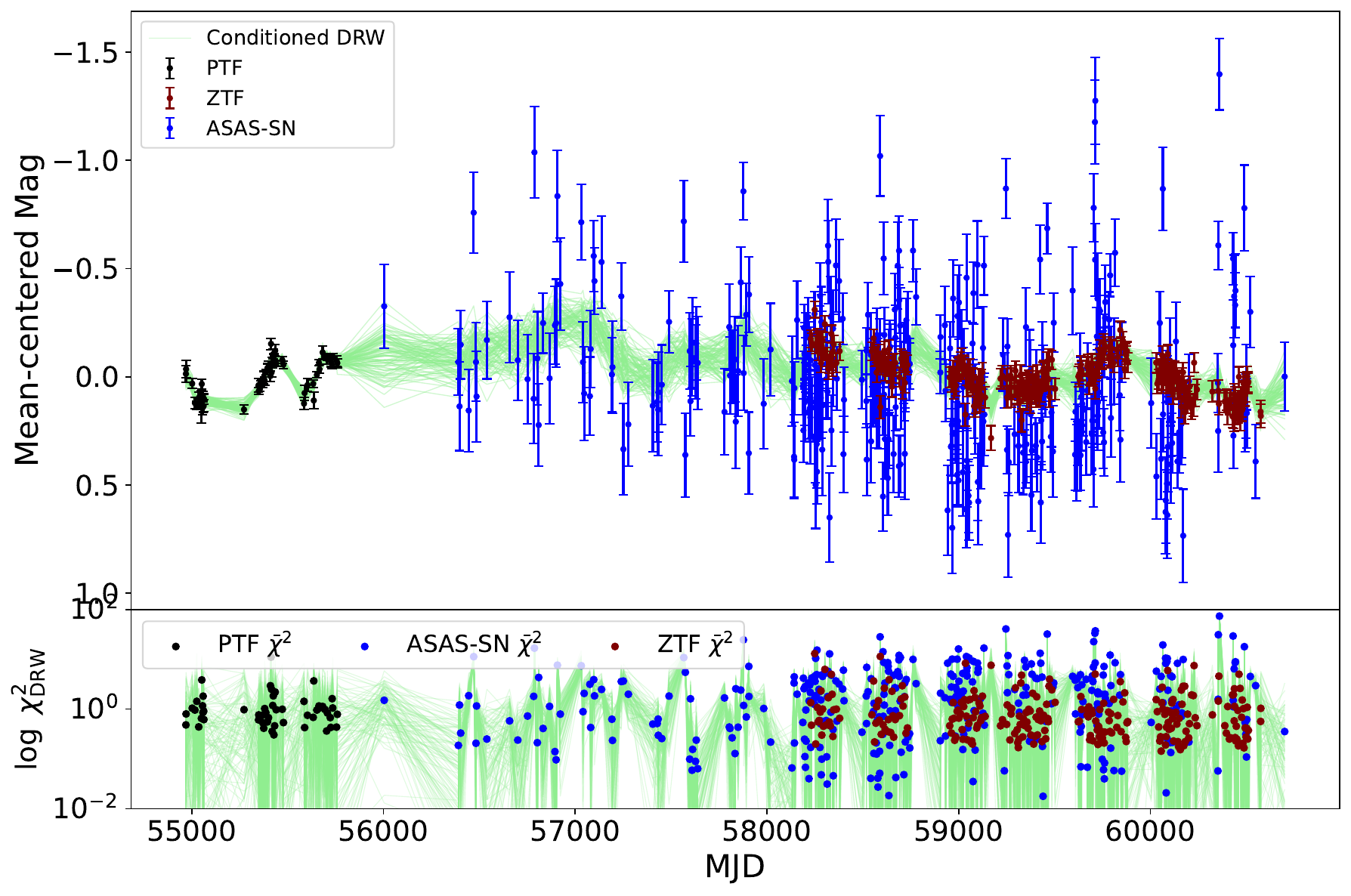}
    \caption{Upper panel: combined mean-centered lightcurve of the PTF candidate, as in Figure~\ref{fig:bestfit-chi2-drw}. The light-green curves show 100 DRW realizations conditioned on the observed data. Lower panel: Logarithmic per-epoch $\chi^2_{\rm DRW}$ contributions for the individual realizations (light-green); the colored points show the mean $\bar{\chi}^2_{\rm DRW}$ at each epoch for PTF (black), ASAS-SN (blue), and ZTF (dark red).}
    \label{fig:drw-chi2-conditioned}
\end{figure*}

\begin{figure}
    \centering
    \includegraphics[width=\columnwidth]{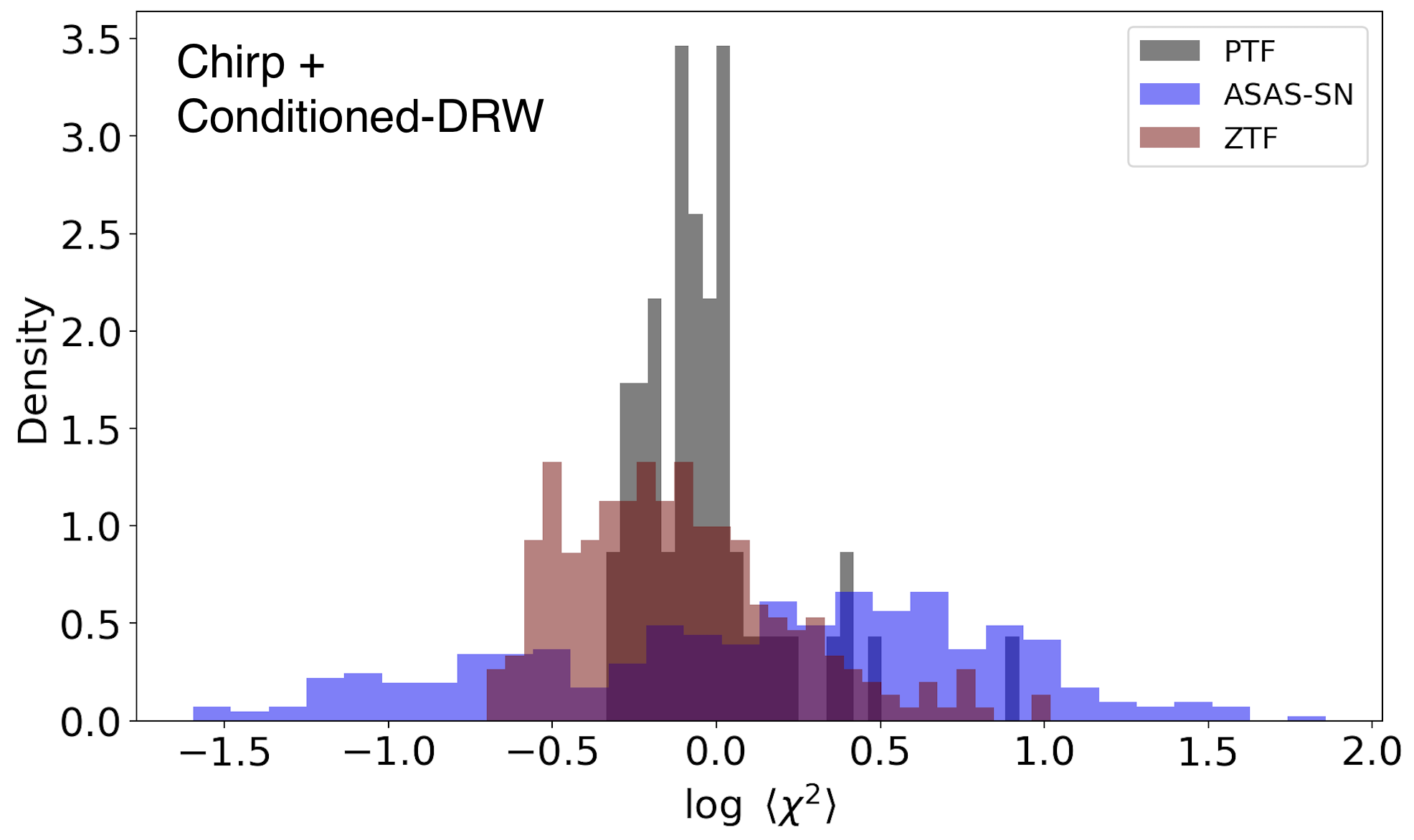}\\
    \includegraphics[width=\columnwidth]{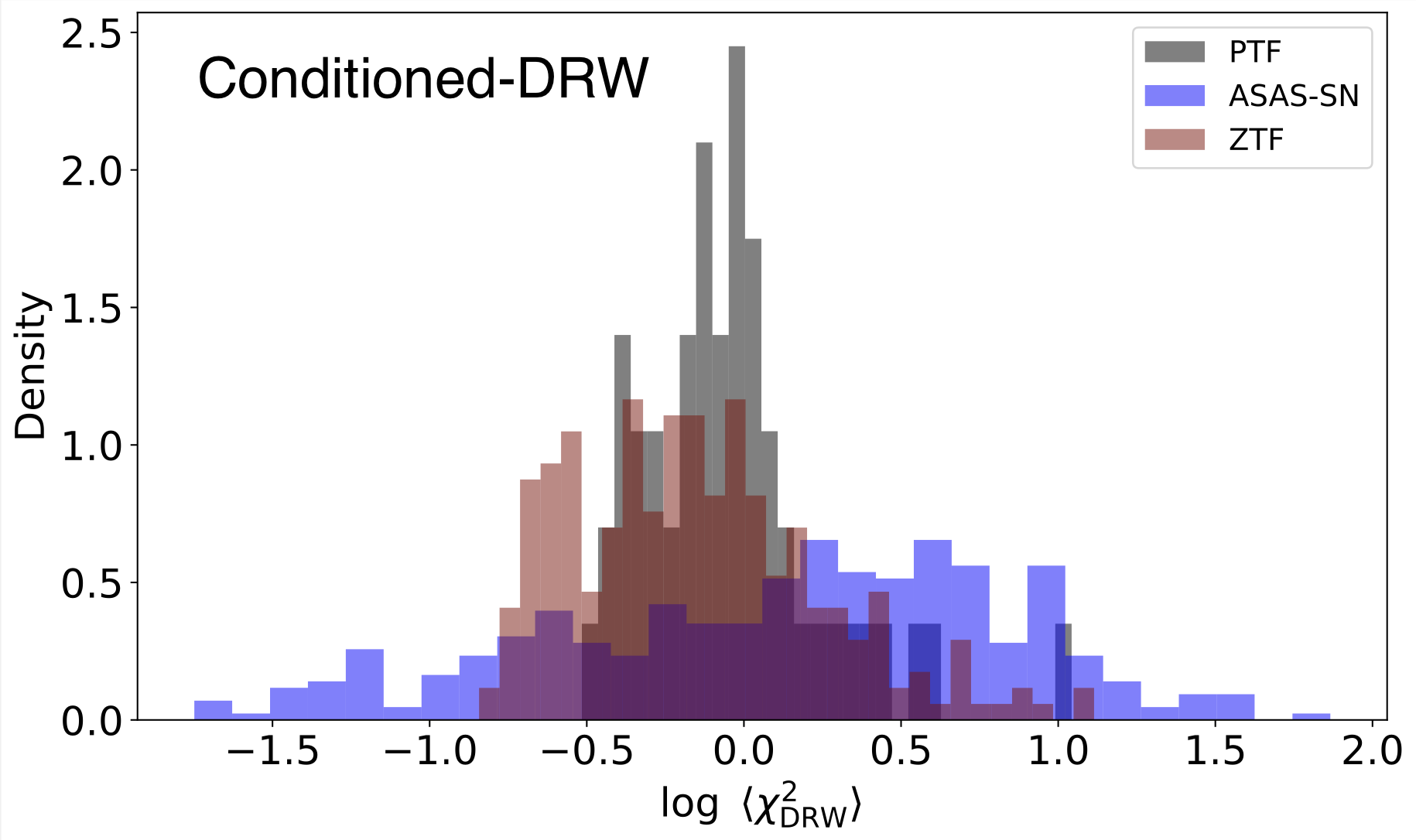}
    \caption{Normalized distributions of the per-epoch average-$\chi^2$ contributions for PTF (gray), ASAS-SN (blue), and ZTF (dark red). The upper panel shows the chirp-plus-conditioned-DRW model; the lower panel shows the conditioned-DRW model alone. The distributions are formed from the mean contributions shown in the lower panels of Figures~\ref{fig:bestfit-chi2-drw} and \ref{fig:drw-chi2-conditioned}, respectively.}
    \label{fig:chi2-hist-2}
\end{figure}


Figure~\ref{fig:chi2-hist-2} shows substantial overlap between the per-epoch $\chi^2$ distributions for the chirp-plus-conditioned-DRW model and the conditioned-DRW model alone. The PTF distributions are concentrated near $\log\langle\chi^2\rangle\simeq 0$, with most of their density roughly between $-0.2$ and $+0.2$. The ZTF distributions have a higher density near 0 and most values approximately from $-0.7$ to $+0.5$, and extend to about $+1$. ASAS-SN has the broadest distribution, spanning roughly $-1.6$ to $+1.8$. These ranges are similar for the two model choices within each survey.
Overall, the histograms show no consistent shift toward lower $\chi^2$ when the best-fit chirp model is included. Any differences appear modest and are likely due to stochasticity in the noise model, compared with the spread within the survey distributions. Both models therefore describe the data comparably well, so these $\chi^2$ statistics cannot distinguish them, while the broad ASAS-SN distribution reflects its poorer photometric quality. Note that our $\chi^2$ is not normalized by the number of model parameters (it is not a reduced $\chi^2$), so it carries no penalty for model complexity.

\subsection{False positive rate}
\label{sec:fp_rate}

We classify all 33 candidates as false positives, rather than as binaries with a weak chirp, for three reasons. (i) The combined posterior is inconsistent with the PTF-only posterior for all 33 sources (\S~\ref{sec:candidates}). If the signal were produced by a binary, the PTF-only model should continue to describe the later ASAS-SN and ZTF data. (ii) For the top candidate, adding the best-fit chirp to the data-conditioned DRW does not shift the per-epoch $\chi^2$ distributions toward lower values (\S~\ref{sec:fitting}). (iii) The injections show that a DRW can produce high $z_A$ and $z_f$ over a few cycles (\S~\ref{sec:amp_freq}) and that the PTF baseline cannot measure $\dot f$ (\S~\ref{sec:chirp_rate}), so a good PTF-only fit is expected from noise alone and does not by itself indicate a binary.

Overall, we conclude that PTF lightcurves can be used to select candidate periodic quasars, but their baseline is too short to measure a GW-driven chirp robustly.  A convincing candidate should satisfy the following conditions: (1) a strong deterministic component, (2) a posterior for $\dot f$ that is separated from the prior and the false distribution of $\dot f$ we get from the DRW simulations, and (3) consistency of the best-fit frequency and phase when the baseline is extended with independent survey data.  The current 33-object list satisfies only the first, model-dependent condition.  
Longer baselines, from the same or an independent survey, are therefore needed before claiming a chirp detection.

Since all 33 sources are false positives under these criteria, $\mathcal{F}_{\rm obs}=\mathcal{F}_{\rm obs,~FC}=9.3\times10^{-4}$ in the PTF analysis. 
Under the definition of a false chirp as an amplitude-selected, multi-cycle chirp-model fit that is not confirmed by a longer baseline, the empirical tail is heavier than the standard DRW tail, or 
\begin{equation}
    \mathcal{F}_{\rm obs,~FC} (z_{\rm A,th})> \mathcal{F}_{\drw}(z_{\rm A,th})
    \label{eq:false_chirp_excess}
\end{equation}
for both the fiducial $z_{\rm A,th}=5$ and for any $z_{\rm A,th}$ between 3 and 10, as shown in Figure~\ref{fig:N_zth}. 
This does not contradict the larger black population in the left-hand panels, because it measures periodicity-like signals using $z_A$ and $z_f$, while Equation~\ref{eq:false_chirp_excess} refers to coherent multi-cycle fits and their failure under baseline extension.  So standard DRW can overpredict periodic false alarms, but it underrepresents the observed coherent false-chirp tail. 

\subsection{A fine-tuned threshold does not remove false detections}
\label{sec:why_fp}

The threshold $z_{\rm A,th}=5$ was defined using simulations matched to the PTF cadence, baseline, and photometric uncertainties. It does not, however, remove false detections from the real sample. First, real quasar variability may depart from the stationary DRW with $\tau$ from \citet{MacLeod2010}(see discussion in \S~\ref{sec:summary}). A different noise model, such as the damped harmonic oscillator \citep[DHO; ][]{Yu2022}, may produce coherent multi-cycle periodicity rates that a DRW-calibrated threshold does not predict. This is why the observed false-chirp tail is heavier than the DRW expectation (Equation~\ref{eq:false_chirp_excess}). Additionally, $z_A$ and $z_f$ constrain only the amplitude and frequency, not $\dot f$, which is unmeasurable over the PTF baseline (\S~\ref{sec:chirp_rate}); persistence over an extended baseline is therefore the confirmation test.

For another existing survey or a future survey with different source and survey properties, the false-chirp yield should be rescaled using the measured rate and recomputed with injections using that survey's cadence and errors.

Additionally, detections made in other surveys with PTF-like quality or much better data, e.g. in wide field LSST observations in any given band measured with rolling cadence, need to satisfy the same requirements; with multiband data, the same signal should also appear consistently across bands. Injection tests are therefore a necessary minimum for quantifying false-alarm rates, but not sufficient. The DRW-calibrated threshold here still admitted false detections, likely because the DRW is an imperfect model of real quasar variability. 
Finally, the fact that the 33 PTF candidates, and especially their disappearance under a longer baseline, motivate an empirical null model or a richer stochastic family \citep[e.g.][]{Stone2022}.  Possible next steps include mixtures of DRW components, flexible Gaussian-process kernels \citep{Kelly2014,Zu2013}, nonstationary amplitudes, and neural network models trained on real quasars \citep{Fagin2024,Sellam2026,Shen2026}. Any such model should be calibrated with the same cadence, gaps, photometric errors, and candidate-selection cuts as the chirp search.

\section{Summary and Discussion}
\label{sec:summary}

We apply a Bayesian chirp-plus-DRW model to PTF-matched simulations and to 35,383 observed quasars to determine which properties of a possible binary signal can be measured with PTF data. The simulations recover the amplitude and orbital frequency most effectively for periods of roughly three months to one year, especially when the deterministic signal is several times stronger than the DRW variability. Recovery improves as the injected signal-to-noise ratio increases, and degrades at the shortest injected periods ($P_{\rm inj}\lesssim 3$ months), possibly owing to aliases from the PTF observing window and residual periodic calibration systematics such as the lunar cycle. The injected GW-driven frequency derivatives are too small to measure over the PTF baseline, so successful recovery of amplitude and frequency does not demonstrate recovery of a chirp rate. These results are derived for a fixed grid of injected periods and SNRs, so their generalization to a continuous binary population should be made with care.

DRW-only simulations can produce high amplitude and frequency significance because stochastic variability can resemble a periodic signal over a few cycles. They do not, however, produce a comparable population with significant frequency derivatives. We therefore use $z_A=5$ as a PTF-specific screening threshold, not as a universal five-sigma threshold or a chirp-detection criterion. Requiring both $z_A\geq 5$ and $z_f\geq 5$ selects 69 sources; 33 of these show more than two apparent cycles. All 33 fail to maintain consistent chirp parameters when the baseline is extended with ASAS-SN and ZTF observations. Under these cuts, the resulting empirical rate is $33/35{,}383\simeq 9.3\times10^{-4}$, or about 9 apparent false chirps per 10,000 quasars. This equals the number of candidates that persisted in \citet{Charisi2016}, although the two sets of sources differ -- both correspond to roughly one source per 1000 quasars, which may reflect the level at which DRW-calibrated significance fails for real quasars.
Standard DRW simulations overpredict the number of sources passing the amplitude and frequency cuts, so these cuts alone cannot separate chirps from DRW noise; a like-for-like comparison for coherent multi-cycle fits would require applying the cycle cut to the DRW-only simulations. These results describe different null-test outcomes.
False detections are not avoided despite the PTF-matched calibration because the simulations assume DRW noise, which does not capture all of the variability of real quasars, and because $z_A$ and $z_f$ do not constrain $\dot f$ (\S~\ref{sec:why_fp}).

The strongest PTF-only candidate illustrates the limitation: despite high amplitude and frequency significance, its preferred parameters shift when the additional surveys extend the baseline by about 13 years, and the signal does not remain phase-coherent. For this source, the per-epoch chi-squared distributions for the chirp-plus-conditioned-DRW model and the conditioned-DRW model alone overlap substantially, showing no clear preference for the added chirp component. Because the DRW realizations are conditioned on the observed data, this comparison is a conditional fit diagnostic rather than an independent predictive test. The ASAS-SN data are considerably noisier than PTF and ZTF and carry little weight in the combined fit, so we do not expect this conclusion to depend on them.

A caveat of this work is that we adopt the empirical DRW model for the stochastic AGN variability, as in \citet{Xin2026}. Other noise models can describe certain structural features better and capture the complex underlying processes \citep{Yu2022,Shen2026}. For example, the DRW characteristic timescale can miss short-timescale structure. \citet{Yu2022} fit a DHO model that allows a more flexible power-spectrum and explicitly measure perturbation timescale and amplitude; the fitted DHO parameters show wavelength dependence and correlations with AGN properties. Complementarily, \citet{Shen2026} use an attentive neural process (ANP) to reconstruct noisy, irregular light curves jointly across all six LSST bands and infer AGN parameters. On simulated LSST data, the ANP approaches the per-object DRW Gaussian-process baseline overall, while improving power-spectrum reconstruction and AGN parameter recovery. Our false-alarm calibration is therefore conditional on the DRW assumption (see \S~\ref{sec:why_fp}).

The PTF analysis therefore provides a useful screen for periodicity-like variability, but does not establish a gravitational-wave-driven chirp in the selected sample. A convincing chirp claim requires a frequency-derivative posterior that is distinct from both the prior and the DRW null distribution, together with persistence of the same phase evolution across a longer baseline and independent surveys. Injection tests calibrated to each survey's cadence, gaps, photometric uncertainties, and candidate-selection cuts are needed to measure false-alarm rates reliably.


\begin{acknowledgments}
  Chengcheng Xin thanks the support by the Black Hole Initiative, which is funded by grants from the John Templeton Foundation (Grant \#63445) and the Gordon and Betty Moore Foundation (Grant \#13526), although the opinions expressed in this work are those of the author(s) and do not necessarily reflect the views of these Foundations. MC is funded by the European Union (ERC-StG-2023, MMMonsters, 101117624).
  The authors thank Prof. Maximiliano Isi, Prof. Will Farr for useful discussions. 
\end{acknowledgments}

\software{\textsc{numpyro} \citep{phan2019composable,bingham2019pyro};
\textsc{celerite2} \citep{celerite1,celerite2}};
\textsc{Python} \citep{python};
\textsc{The Software Citation Station} \citep{software-citation-station-paper, software-citation-station-zenodo}.

\appendix

\section{Generating Data-conditioned DRW Lightcurve}
\label{sec:dc-drw}
We generated data-conditioned damped-random-walk (DRW) realizations from the combined PTF, ASAS-SN, and ZTF lightcurves. Before combining the surveys, we subtracted the arithmetic mean magnitude of each survey from its measurements. For observation $i$ from survey $s(i)$, the centered magnitude is
\begin{equation}
    y_i = m_i - \bar{m}_{s(i)} .
\end{equation}
We retained all observations and their reported uncertainties, including observations from different surveys at the same epoch. Times were converted to years relative to the earliest observation:
\begin{equation}
    t_i = \frac{\mathrm{MJD}_i - \mathrm{MJD}_{\min}}{365} .
\end{equation}

We modeled the centered measurements as a Gaussian process with a constant mean $\mu$ and an exponential covariance,
\begin{equation}
    k(t_i,t_j)
    = \sigma^2 \exp\!\left(-\frac{|t_i-t_j|}{\tau}\right) ,
    \label{eq:dcdrw-kernel}
\end{equation}
where $\sigma$ is the stationary standard deviation and $\tau$ is the damping timescale. The observation covariance includes the reported measurement uncertainties $\epsilon_i$:
\begin{equation}
    C_{ij} = k(t_i,t_j) + \epsilon_i^2\delta_{ij} ,
    \label{eq:dcdrw-covariance}
\end{equation}
where $\delta_{ij}$ is the Kronecker delta. We estimated $\mu$, $\sigma$, and $\tau$ by maximizing the Gaussian-process marginal likelihood,
\begin{equation}
    \ln \mathcal{L}
    = -\frac{1}{2}\left[
        (\mathbf{y}-\mu\mathbf{1})^{\mathsf T}
        \mathbf{C}^{-1}
        (\mathbf{y}-\mu\mathbf{1})
        + \ln\det\mathbf{C}
        + N\ln(2\pi)
    \right] .
    \label{eq:dcdrw-likelihood}
\end{equation}
The optimization was performed in $\log\sigma$ and $\log\tau$, with broad bounds set by the data scale, cadence, and time baseline. We used three initial timescales spanning the observed cadence and baseline, retained the finite fit with the largest likelihood, and held its parameters fixed when generating
realizations.

We evaluated the conditional distribution of the latent DRW process at the unique epochs in the combined lightcurves. Let $t_*$ denote these epochs. The conditional mean is
\begin{equation}
    \boldsymbol{\mu}_{*|y}
    = \hat{\mu}\mathbf{1}
      + \mathbf{K}(t_*,t)\mathbf{C}^{-1}
        (\mathbf{y}-\hat{\mu}\mathbf{1}) ,
\end{equation}
and the conditional covariance is
\begin{equation}
    \boldsymbol{\Sigma}_{*|y}
    = \mathbf{K}(t_*,t_*)
      - \mathbf{K}(t_*,t)\mathbf{C}^{-1}\mathbf{K}(t,t_*) ,
    \label{eq:dcdrw-conditional-covariance}
\end{equation}
where $\mathbf{K}$ is the covariance matrix defined by Equation~\ref{eq:dcdrw-kernel}. We symmetrized the conditional covariance and added a small diagonal regularization term before computing its Cholesky factor $\mathbf{L}$, satisfying $\mathbf{L}\mathbf{L}^{\mathsf T}=\boldsymbol{\Sigma}_{*|y}$. We then drew 100 realizations:
\begin{equation}
    \mathbf{g}^{(r)}_*
    = \boldsymbol{\mu}_{*|y}+\mathbf{L}\mathbf{z}^{(r)} ,
    \qquad
    \mathbf{z}^{(r)}\sim\mathcal{N}(\mathbf{0},\mathbf{I}) ,
    \qquad r=1,\ldots,100 .
    \label{eq:dcdrw-draws}
\end{equation}
A fixed random seed was used for reproducibility. The draws represent the latent DRW process: measurement errors enter the fit but are not added again to the realizations. Uncertainty in the fitted DRW parameters is not propagated.

For each realization, we calculated the per-observation squared residual in units of the reported measurement error:
\begin{equation}
    \chi^2_{i,r}
    = \left[\frac{y_i-g^{(r)}(t_i)}{\epsilon_i}\right]^2 ,
    \qquad
    \bar{\chi}^{\,2}_i
    = \frac{1}{100}\sum_{r=1}^{100}\chi^2_{i,r} .
    \label{eq:dcdrw-chi2}
\end{equation}
At epochs shared by multiple measurements, the same latent DRW value was compared with each measurement using its own uncertainty. The plotted $\bar{\chi}^{\,2}_i$ values are averages of per-observation contributions, not a total goodness-of-fit statistic. Because the realizations are conditioned on the same observations used for fitting, they illustrate conditional flexibility and are not independent or out-of-sample predictions.

\section{Computational cost}
\label{sec:runtime}

\begin{figure}
    \centering
    \includegraphics[width=0.5\columnwidth]{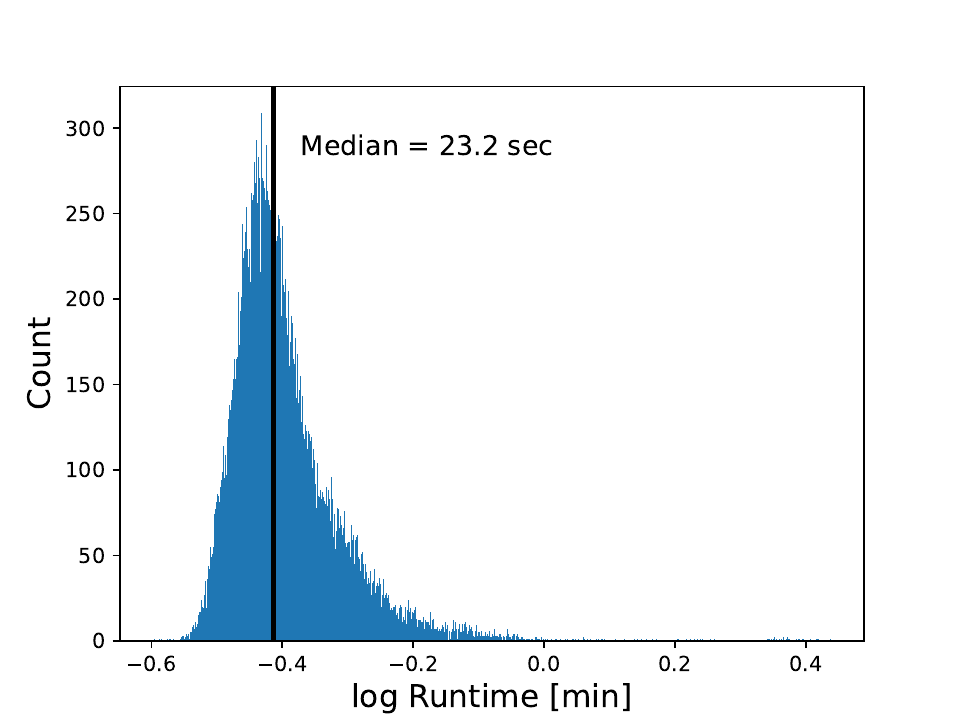} 
    \caption{Runtime distribution for the PTF sources; the median is approximately 23.2 s.}
    \label{fig:runtime}
\end{figure}

For completeness, Figure~\ref{fig:runtime} shows the runtime distribution for the PTF fits.  The median runtime is approximately 23.2 s per source in the implementation used for this draft.  This cost is compatible with applying the model to the full PTF sample and with rerunning the most promising objects after adding external survey data.

\section{Other PTF top candidate lightcurves}
\label{sec:other_lc}
\begin{figure}
    \centering
    \includegraphics[width=0.42\columnwidth]{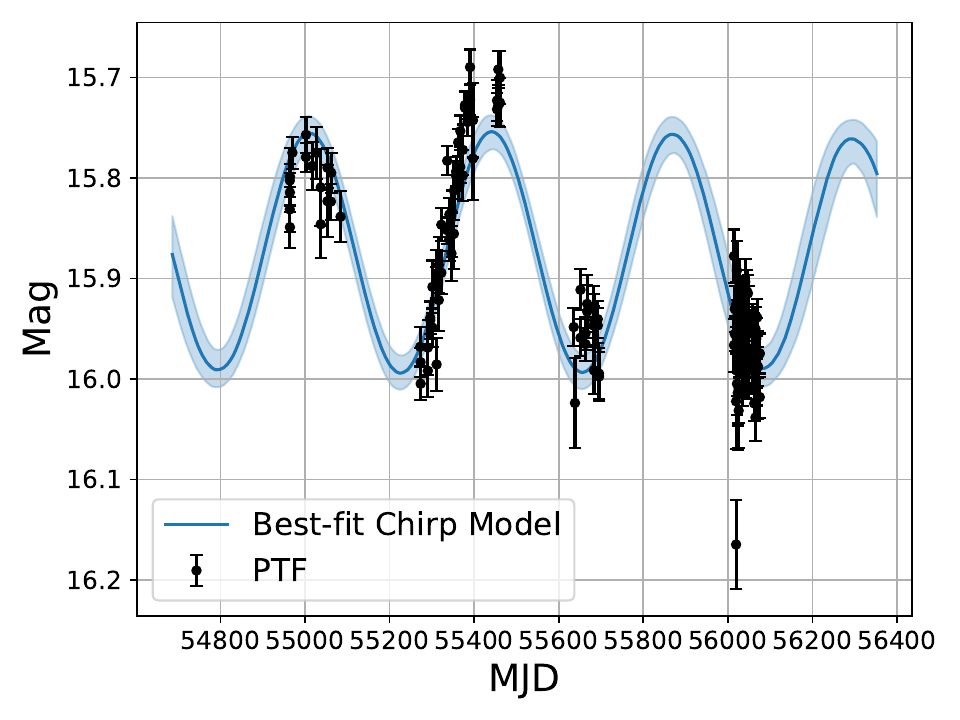} 
    \includegraphics[width=0.42\columnwidth]{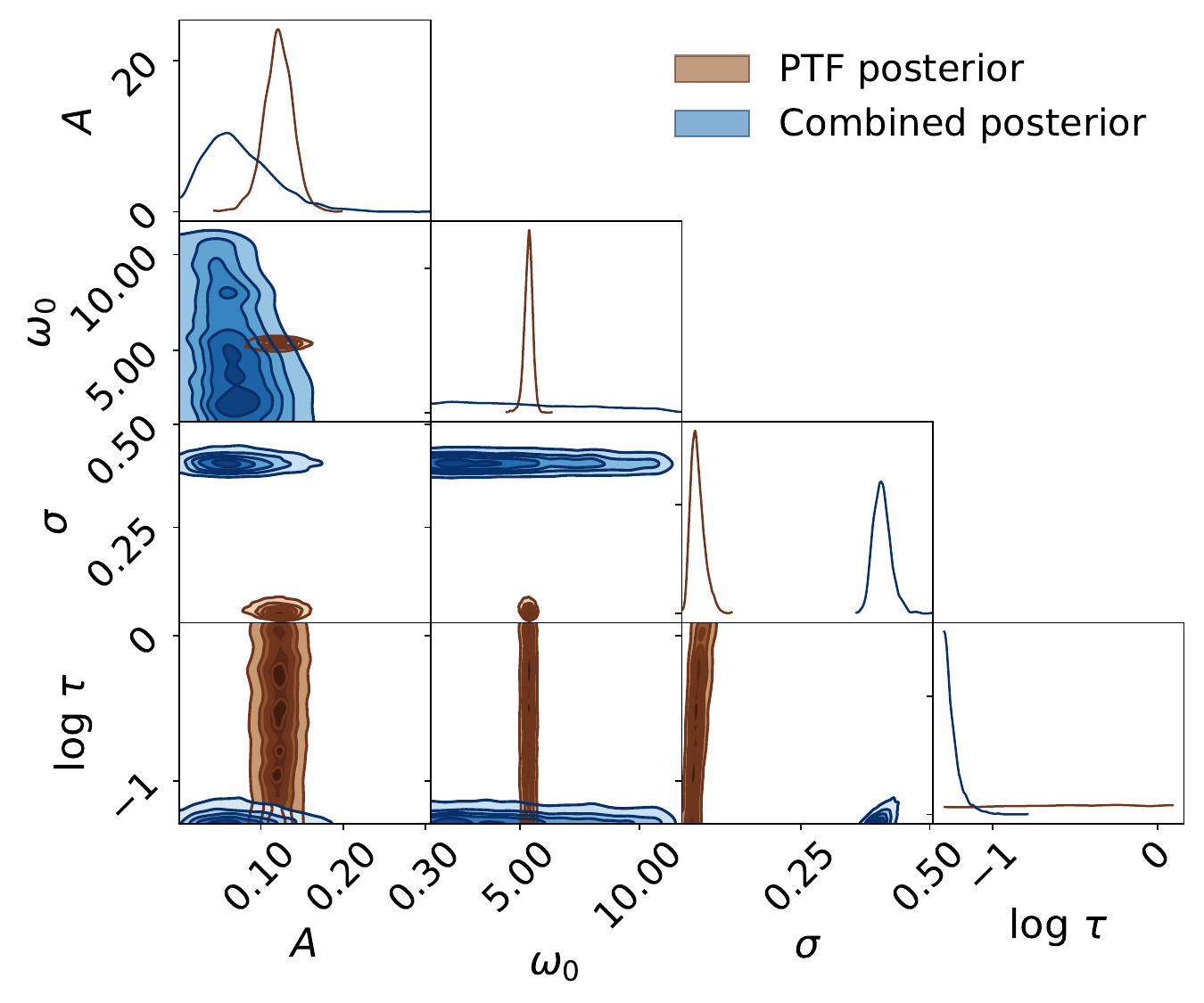} 
    \caption{Figures~\ref{fig:lc-4}-\ref{fig:lc-25} show the same panels as Figure~\ref{fig:PTF_candidate} for other top chirp sources from PTF. The source name of this lightcurve is \texttt{WISEA J153731.03+234309.0}. We simply the captions in the rest of the lightcurves and only show their source names. }
    \label{fig:lc-4}
\end{figure}

\begin{figure}
    \centering
    \includegraphics[width=0.42\columnwidth]{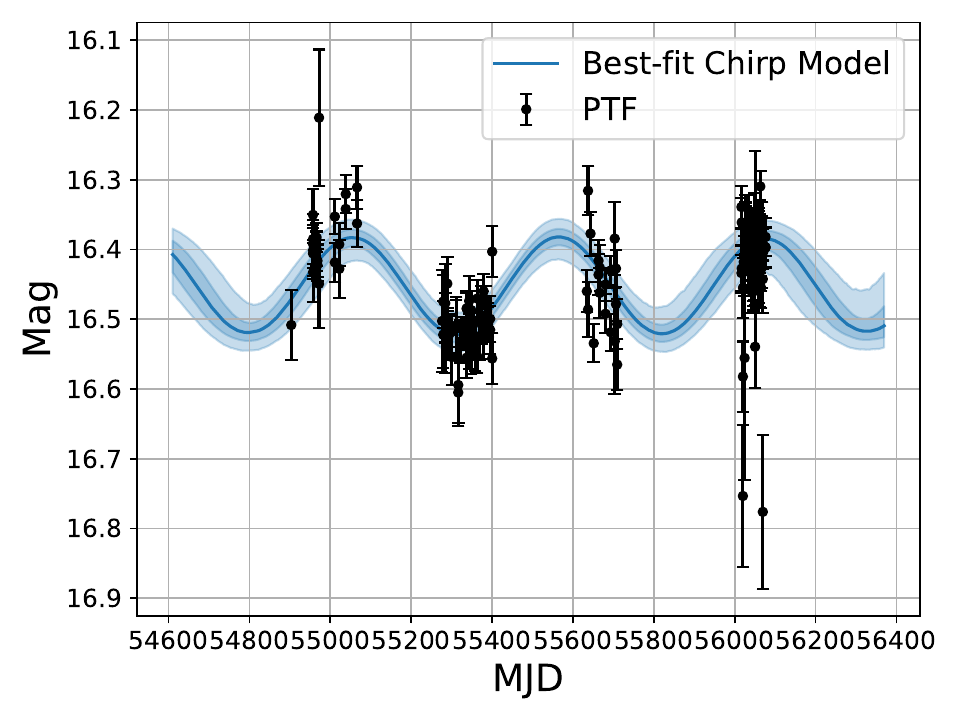} 
    \includegraphics[width=0.42\columnwidth]{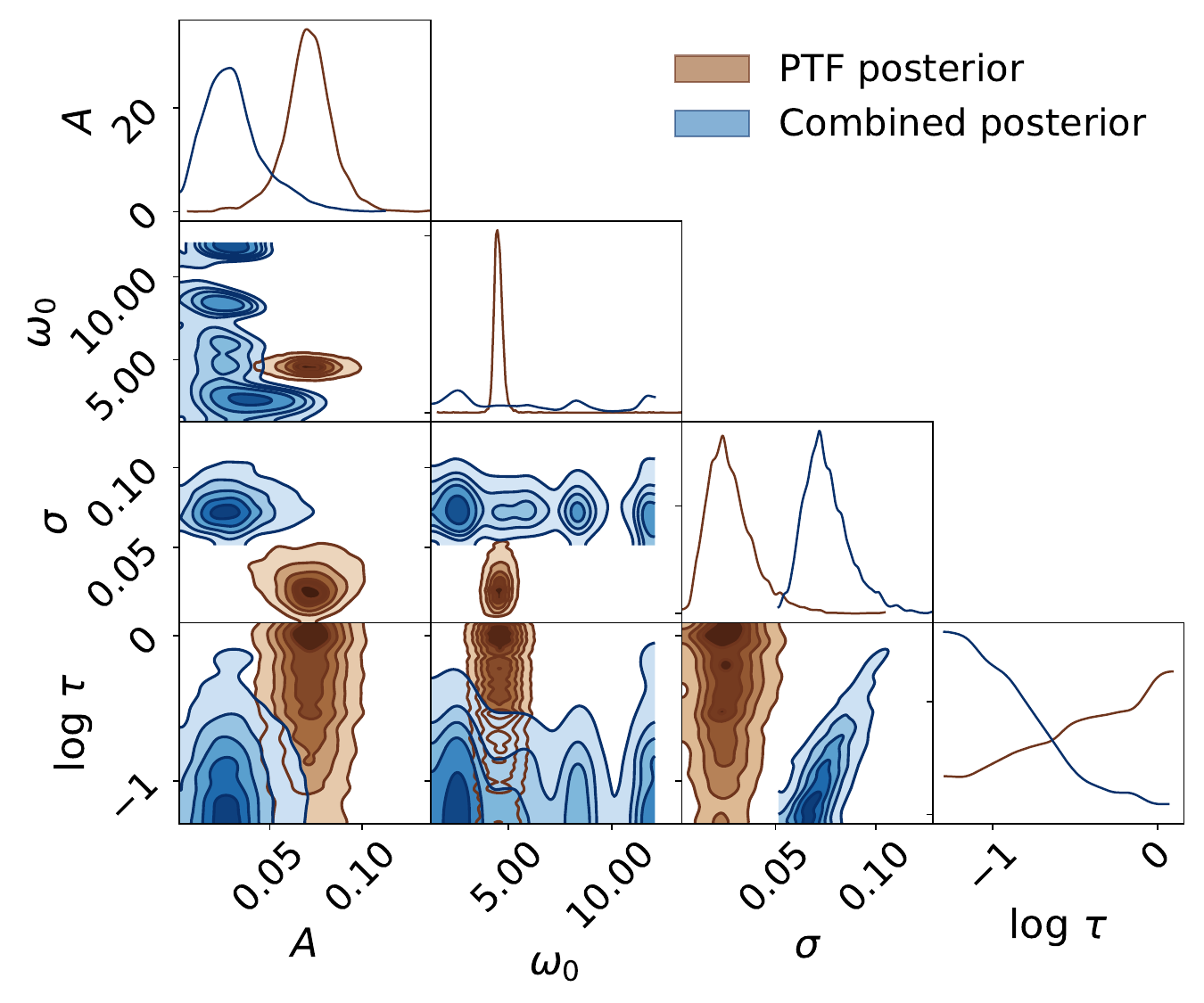} 
    \caption{Source name: \texttt{WISEA J143025.78+415956.6} or \texttt{2MASS J14302580+4159572}. }
    \label{fig:lc-9}
\end{figure}

\begin{figure}
    \centering
    \includegraphics[width=0.43\columnwidth]{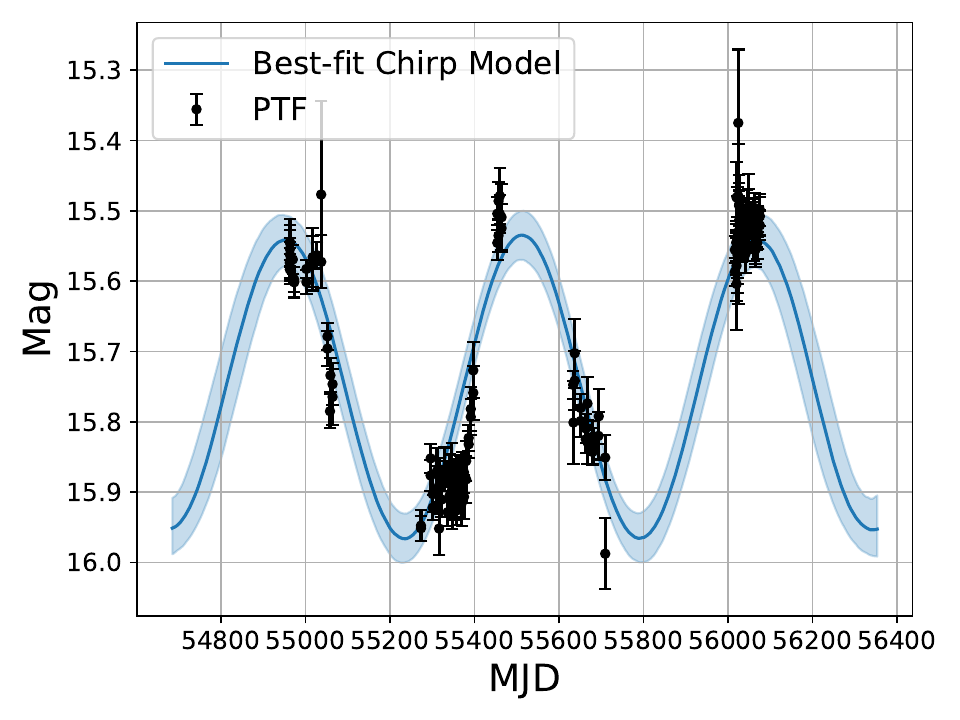} 
    \includegraphics[width=0.43\columnwidth]{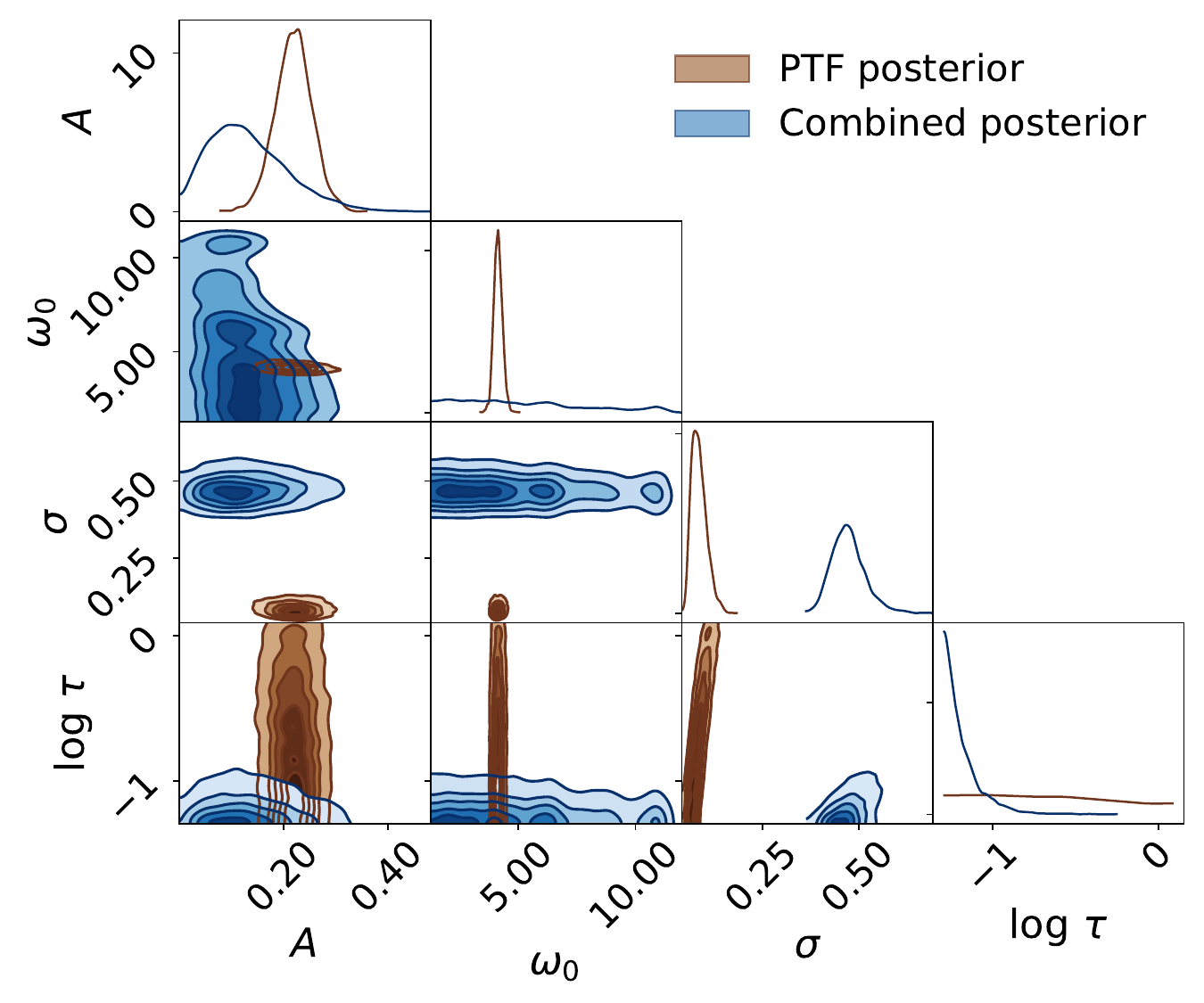} 
    \caption{Source name: \texttt{WISEA J155346.74+131228.1}. }
    \label{fig:lc-12}
\end{figure}

\begin{figure}
    \centering
    \includegraphics[width=0.43\columnwidth]{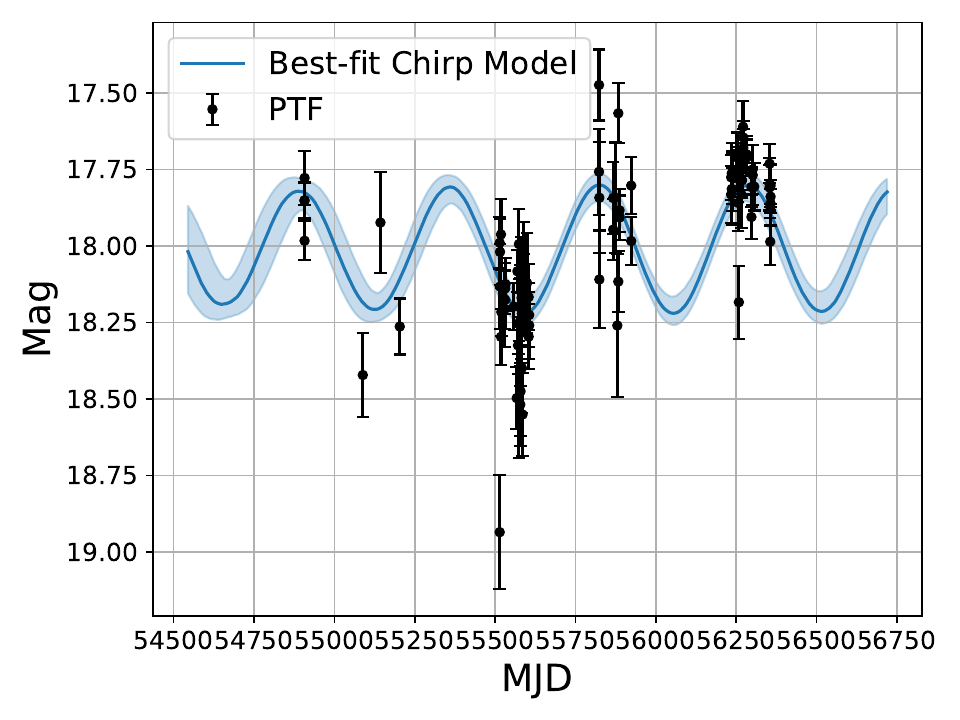} 
    \includegraphics[width=0.43\columnwidth]{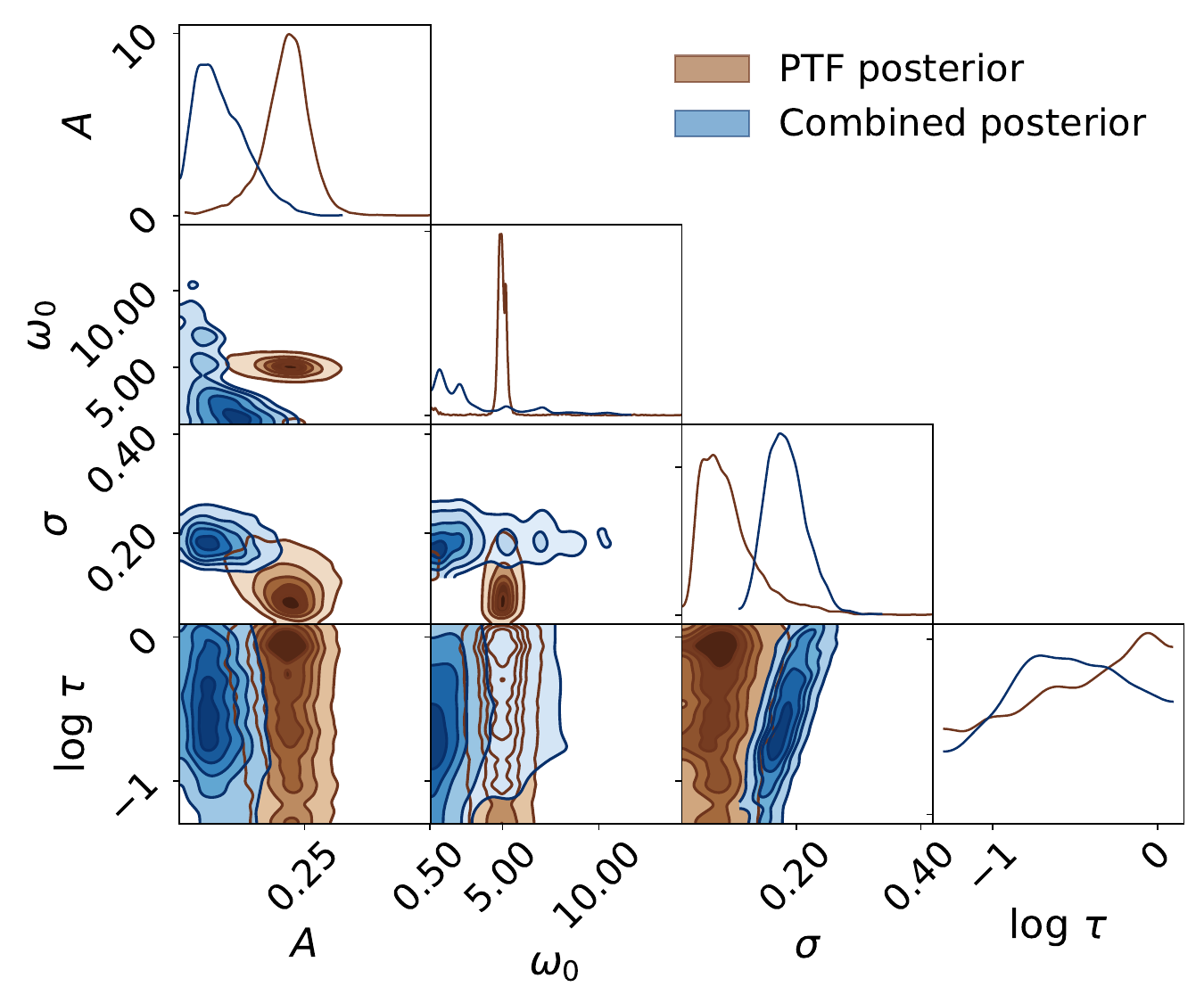} 
    \caption{Source name: \texttt{WISEA J092730.08+462557.6}. }
    \label{fig:lc-13}
\end{figure}

\begin{figure}
    \centering
    \includegraphics[width=0.43\columnwidth]{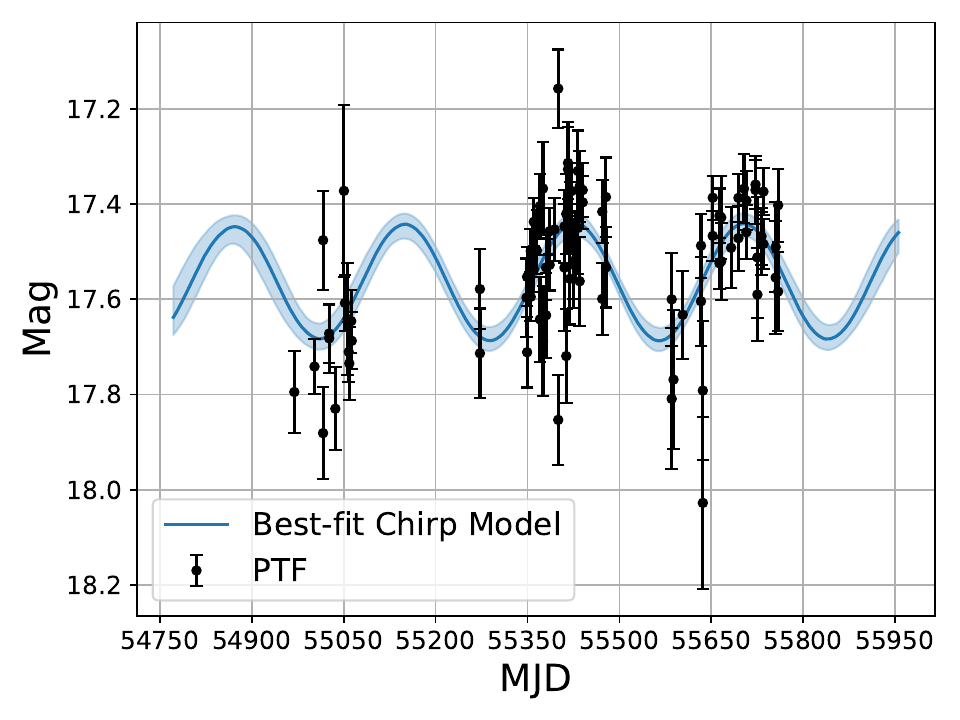} 
    \includegraphics[width=0.43\columnwidth]{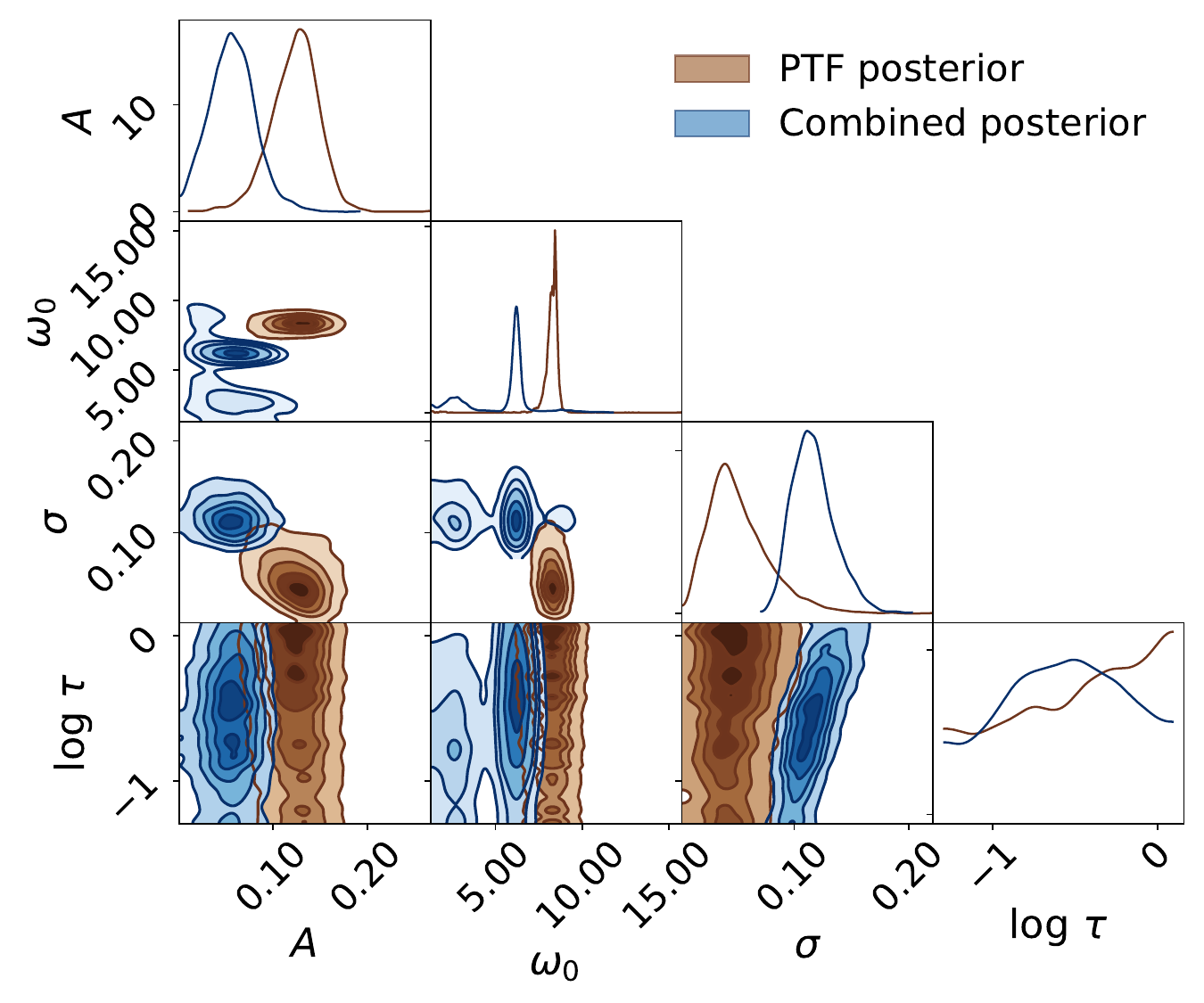} 
    \caption{Source name: \texttt{GALEXASC J163626.28+251058.8} or \texttt{WISEA J163626.40+251057.3}. }
    \label{fig:lc-17}
\end{figure}

\begin{figure}
    \centering
    \includegraphics[width=0.43\columnwidth]{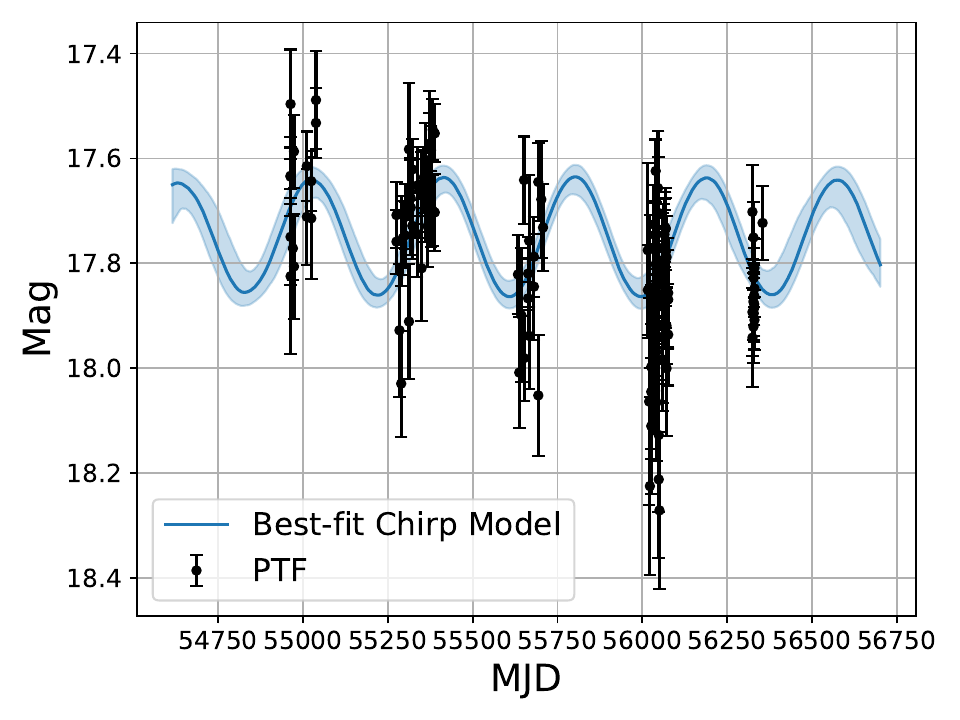} 
    \includegraphics[width=0.43\columnwidth]{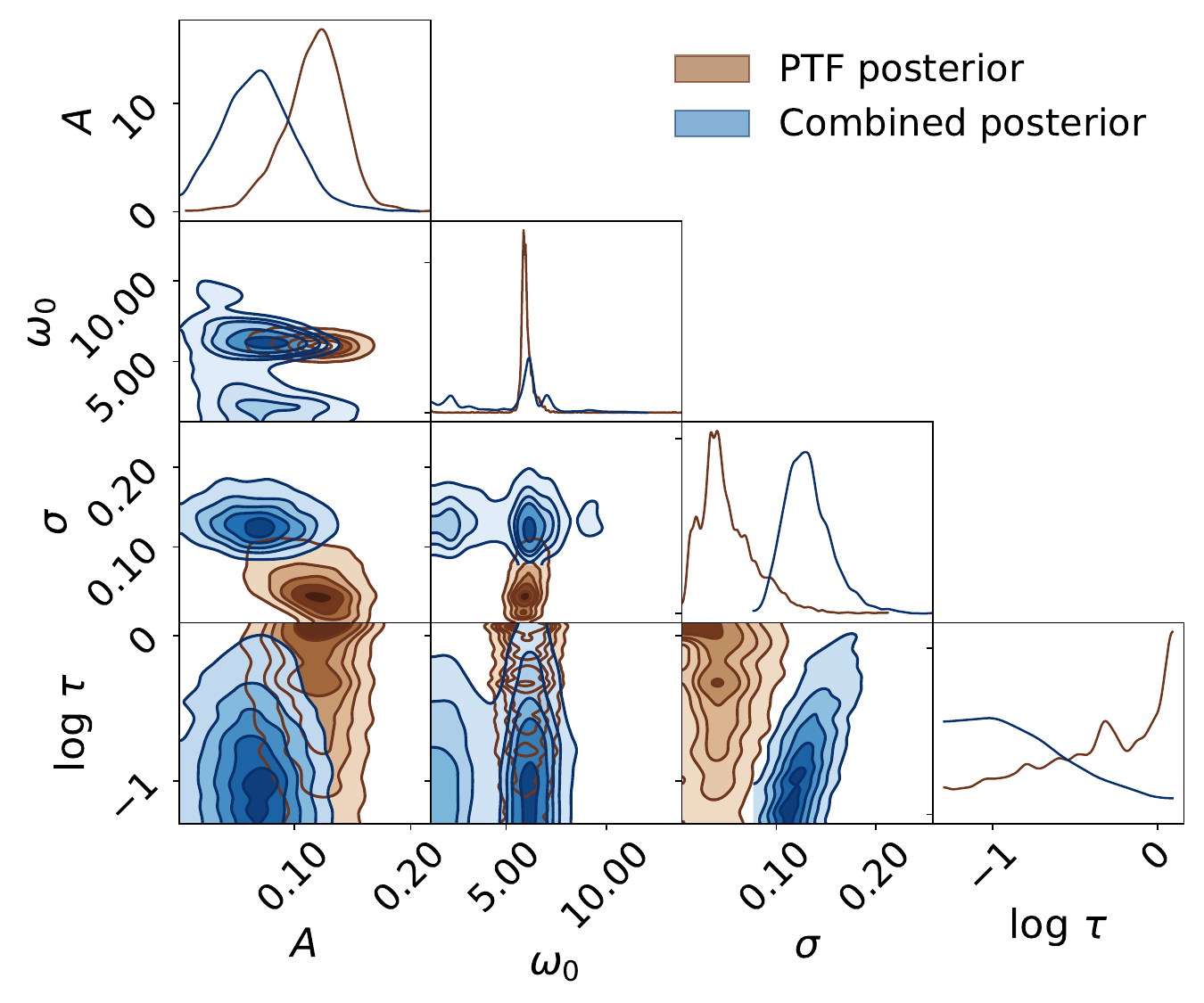} 
    \caption{Source name: \texttt{WISEA J140150.42+391536.9}. }
    \label{fig:lc-25}
\end{figure}

In this Appendix, we show some other interesting lightcurves, in Figures~\ref{fig:lc-4} -- \ref{fig:lc-25}. These are sources whose lightcurves have apparent well-fitted chirp models, while their best-fit Chirp + DRW models drift with extended ASAS-SN and ZTF lightcurves. 

\clearpage
\bibliographystyle{aasjournal}
\bibliography{cx}
\end{document}